\documentclass[floats,floatfix,amssymb,prd,twocolumn,superscriptaddress,nofootinbib,preprintnumbers]{revtex4-1}

\usepackage{subcaption,ragged2e}
\usepackage{float}
\DeclareCaptionJustification{justified}{\justifying}
\usepackage{amssymb,amsmath,verbatim,mathtools,needspace,enumitem,etoolbox,graphicx,microtype,afterpage,bm}
\usepackage{tikz}
\usetikzlibrary{shapes.misc, positioning, arrows.meta}
\usepackage{framed}

\usepackage{hyperref}
\definecolor{linkcolor}{rgb}{0.0, 0.47, 0.75}
\definecolor{citecolor}{rgb}{1.0, 0.5, 0.0}
\definecolor{noteblue}{rgb}{0.0, 0.2, 0.8}
\hypersetup{
  linkcolor  = linkcolor,
  citecolor  = linkcolor,
  urlcolor   = linkcolor,
  colorlinks = true
}
\usepackage{multirow,pifont,lmodern,float,tabularx,booktabs}
\usepackage[all]{hypcap}
\usepackage[T1]{fontenc}
\usepackage[utf8]{inputenc}
\usepackage{cleveref}
\usepackage{float}

\newfloat{alg}{htbp}{loa}

\newenvironment{algorithm*}[1][htbp]{%
    \begin{figure*}[#1]%
    \addtocounter{figure}{-1}
    \refstepcounter{alg}%
    \captionsetup{
        name=ALG.,
        labelsep=colon
    }%
    \hrule height 0.8pt \kern\medskipamount 
}{%
\kern\medskipamount \hrule height 0.8pt 
\end{figure*}%
}

\allowdisplaybreaks
\makeatletter
\let\switch@array\relax
\makeatother

\newcommand{\bxobs}{{\mathbf x_\text{obs}}}

\newcommand{\bs}{\mathbf s}
\newcommand{\bx}{\mathbf x}
\newcommand{\btheta}{\boldsymbol \theta}

\newcommand{\bmu}{\boldsymbol \mu}
\newcommand{\bn}{\boldsymbol n}

\newcommand{\bv}{\mathbf v}

\usepackage{xcolor}
\usepackage[normalem]{ulem}
\newcommand{\bsout}[1]{\textcolor{noteblue}{\bgroup\markoverwith{\textcolor{noteblue}{\rule[0.5ex]{2pt}{0.6pt}}}\ULon{#1}}}

\begin{document}
\title{Distributed sequential simulation-based inference for massive black hole binaries}

\author{Huifang Lyu}
\email{h.lyu@uva.nl}
\thanks{ORCID: 0000-0003-0008-3961}
\affiliation{GRAPPA, Institute of Physics,
University of Amsterdam,
Science Park 904,
1098 XH Amsterdam, The Netherlands}

\author{James Alvey}
\email{jbga2@cam.ac.uk}
\thanks{ORCID: 0000-0003-2020-0803}
\affiliation{Kavli Institute for Cosmology Cambridge, Madingley Road, Cambridge CB3 0HA, United Kingdom}
\affiliation{Institute of Astronomy, University of Cambridge, Madingley Road, Cambridge CB3 0HA, United Kingdom}

\author{Philippa S. Cole}
\email{p.s.cole@qmul.ac.uk}
\thanks{ORCID: 0000-0001-6045-6358}
\affiliation{Astronomy Unit, School of Physical and Chemical Sciences,
Queen Mary University of London, London E1 4NS, United Kingdom}

\author{Valerie Domcke}
\email{valerie.domcke@cern.ch}
\thanks{ORCID: 0000-0002-7208-4464}
\affiliation{Theoretical Physics Department, CERN, 1211 Geneva 23, Switzerland}

\author{Paraskevas Lampropoulos}
\email{p.lampropoulos@uva.nl}
\thanks{ORCID: 0009-0002-9885-3388}
\affiliation{GRAPPA, Institute of Physics,
University of Amsterdam,
Science Park 904,
1098 XH Amsterdam, The Netherlands}

\author{Mauro Pieroni}
\email{mauro.pieroni@csic.es}
\thanks{ORCID: 0000-0003-0665-266X}
\affiliation{Instituto de Estructura de la Materia (IEM), CSIC, Serrano 121, 28006 Madrid, Spain}

\author{Christoph Weniger}
\email{c.weniger@uva.nl}
\thanks{ORCID: 0000-0001-7579-8684}
\affiliation{GRAPPA Institute, Institute for Theoretical Physics Amsterdam,\\
University of Amsterdam, Science Park 904, 1098 XH Amsterdam, The Netherlands}

\begin{abstract}
\noindent
Massive black hole binaries (MBHBs) are one of the key target sources for the Laser Interferometer Space Antenna (LISA). The main data analysis challenge for this source class resides in the very large prior-to-posterior volume ratio that comes with the accurate determination of the parameters of these loud sources. In this work, we present LISA-Falcon for MBHBs, a distributed simulation-based inference (SBI) pipeline for MBHB parameter estimation based on truncated sequential flow-matching posterior estimation. Singular value decomposition and feature-based tokenisation compress the input data, whilst round-based simulations from proposal regions that can both contract and expand between rounds allow for robust zooming-in on the posterior region. The resulting posteriors are accurate, as confirmed by high importance-sampling efficiencies, close agreement with nested sampling, and rank-based coverage tests, both on a specific MBHB event in LDC1-1 (Radler) and 100 random injections.
Because our pipeline is distributed by construction, it immediately extends to the joint inference of two and three MBHBs whose signals overlap. We use this to demonstrate the scalability of the method, and show, for example, that the required number of simulations grows only moderately with the number of sources.

\end{abstract}

\maketitle

\preprint{}

\section{Introduction}\label{sec:intro}

\noindent
Massive black hole binaries (MBHBs) are a key science target for LISA~\cite{AmaroSeoane:2017LISA,LISA:2024hlh}. With a detection horizon extending beyond $z \sim 12$, LISA will provide the first systematic census of these objects in our Universe, addressing questions about their origin, growth, environment, and evolution~\cite{Klein:2015hvg,Barausse:2012fy,AmaroSeoane:2022LISA,LISA:2024hlh}. As some of the loudest sources in the LISA band, observable for days to weeks before merger, they will also act as standard sirens and as probes of strong-field gravity~\cite{Tamanini:2016zlh,LISACosmologyWorkingGroup:2022jok,LISA:2022kgy}.

Given their large expected signal-to-noise ratios (SNRs), relatively quick-to-evaluate waveforms and modest durations with respect to other LISA sources, parameter estimation can be efficiently carried out using likelihood-based samplers \cite{Veitch:2015LALInference,Talbot:2019BayesianGW,Marsat:2021LISABayesianPE,Katz:2020GPU}. This has been demonstrated for a single MBHB in the first LISA Data Challenge (LDC) data set, LDC1-1 (Radler) \cite{Cornish:2020vtw,Katz:2022Pipeline,Jan:2024zhr,Strub:2024kbe}, as well as for the multi-source Sangria data set~\cite{Cornish:2021smq,Weaving:2023fji,Hoy:2023ndx,Jan:2024zhr}. Analyses of the first LISA common data set, Mojito Light~\cite{Babak:2026Mojito}, are also under way.
In the wider LISA data analysis problem, MBHBs will be the foreground to many thousands of galactic binaries (GBs) and an unknown number of extreme-mass-ratio inspirals (EMRIs), which will need to be analysed simultaneously along with the non-stationary, non-Gaussian noise as we move towards a full global fit \cite{Littenberg:2023xpl,Strub:2024kbe,Katz:2024oqg,Deng:2025wgk,Agrawal:2026ohy}.

In this broader setting, the likelihood-based approach becomes increasingly costly, since it relies on an explicit and tractable likelihood, typically under the assumption of stationary, Gaussian noise, which must be extended as more sources, more realistic noise, and data artefacts such as gaps and glitches are included \cite{Burke:2025bun,Burke:2026rjq}. Simulation-based inference (SBI) offers a complementary route~\cite{Cranmer:2020SBIFrontier}. For MBHBs, the key difficulty is the very large prior-to-posterior volume ratio that comes with these loud signals: a network trained on simulations from the full prior must resolve a posterior that occupies a tiny fraction of the prior volume. Sequential methods, which iteratively focus the simulations onto the region of parameter space that is relevant for the observed data, are a natural way to address this~\cite{Papamakarios:2016SNPE,Greenberg:2019APT,Miller:2021hys,Deistler:2022_221004815}. Neural posterior and likelihood estimators~\cite{Papamakarios:2016SNPE,Papamakarios:2018zoy,Greenberg:2019APT,Lueckmann:2021Benchmarking} have been successfully applied to compact binary parameter estimation with ground-based gravitational-wave detectors~\cite{Chua:2019wwt,Green:2020NFGW,Green:2020dnx,Dax:2021RNPE,Gabbard:2022CVAE,Dax:2024mcn}. In particular, truncated sequential SBI has also been applied to LISA for the stochastic gravitational-wave background~\cite{Alvey:2023npw,Alvey:2024uoc} and for EMRIs~\cite{Cole:2025sqo}. For LISA MBHBs, a variety of neural approaches are currently under active development~\cite{MartinVilchez:2025SNL,Spadaro:2026DINGOLISA,Ruan:2023DeepLearningMBHB,Zhao:2022qob,Xu:2024jbo,Ruan:2024qch,Houba:2024mqj,Xu:2024jlv,Houba:2025ckw,Isfan:2026nse,Ruan:2023fce,Du:2023plr,Sun:2026dga,Sun:2025cbo,Liang:2024new,Vilchez:2025nus,Liang:2026FluxMC,Srinivasan:2026bcz,Zhang:2026fwm,Houba:2026qsq}. In this work, we combine truncated sequential SBI \cite{Miller:2021hys, Bhardwaj:2023xph, Deistler:2022_221004815, Cole:2025sqo} with the distributed computing strategies from dynamic SBI~\cite{Lyu:2025dynamicSBI}, implemented in our Falcon framework.\footnote{\url{https://github.com/cweniger/falcon}}

\begin{figure*}[t]
    \centering
    \includegraphics[width=\textwidth]{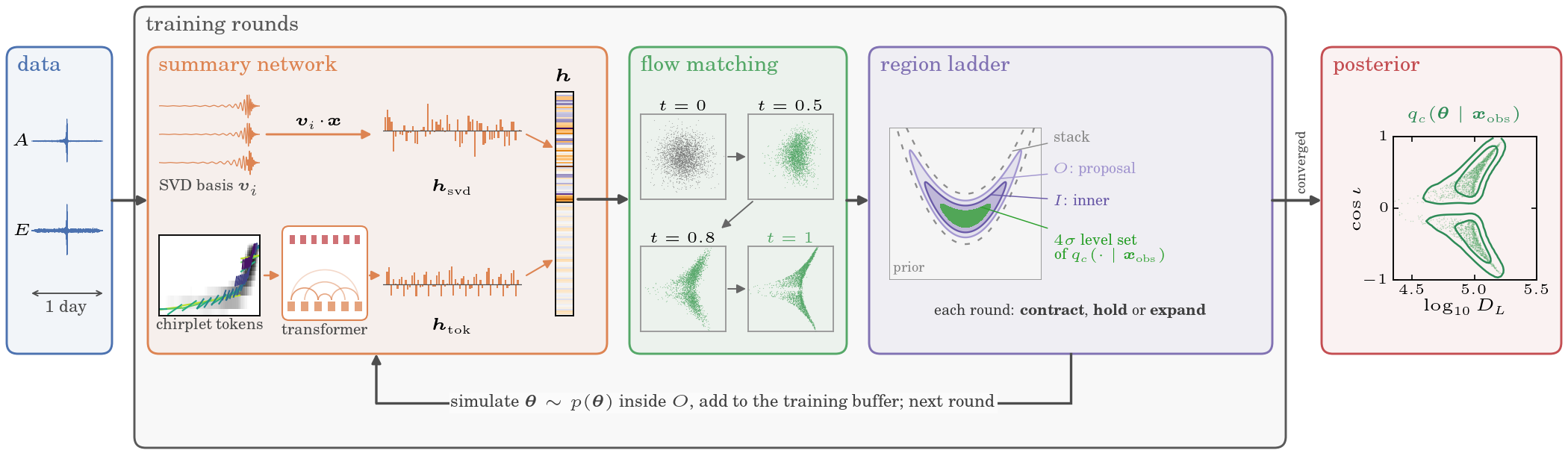}
    \caption{Schematic overview of the inference pipeline: The whitened \(A/E\) data \(\bx\) are mapped to the summary \(\bm{h}\), which combines the projections \(\bm{h}_{\rm svd}\) onto the SVD basis vectors \(\bm{v}_i\)
    with the transformer embedding \(\bm{h}_{\rm tok}\) of the chirplet tokens (Sec.~\ref{sec:compression}). The conditional flow, trained by flow matching, maps a normal distribution centred at 0 to the posterior estimate \(q_c(\btheta\mid\bxobs)\) for the parameter vector \(\btheta\) (App.~\ref{app:fmpe}). The region ladder updates the target and sampling regions, level sets of the best posterior estimate so far, \(q_c(\btheta\mid\bxobs)\), allowing for both a zoom-in or an expansion (Sec.~\ref{sec:ladder}). This sets the prior region for the next round of simulations, which are added to the training buffer. Once the training has converged, \(q_c(\btheta\mid\bxobs)\) is the posterior estimate (right).
    }
    \label{fig:schematic}
\end{figure*}

\medskip

One of the main contributions of this work is to develop embedding strategies to efficiently tackle parameter estimation for, at first, a single MBHB in LISA, before going on to show its extension to multiple overlapping MBHBs. 
As depicted schematically in Fig.~\ref{fig:schematic}, the pipeline involves compressing the whitened \(A\) and \(E\) time-delay interferometry (TDI) channels into ``chirplet tokens'' and projections onto a singular-value-decomposition (SVD) basis. In each training round, a conditional and a marginal flow are trained by flow matching \cite{Lipman:2022FlowMatching}. Then, simulations are refreshed in subsequent rounds by re-simulating from a distribution derived from these two flows. This allows for gradual truncation of the initial prior volume towards the parameter region which contains the posterior, whilst also allowing for expansion between rounds in case of an overconfident and biased conditional flow estimate at an intermediate round. This is a particularly important feature if the networks are being used as iterative proposals in a hybrid setup.
The number of rounds is not fixed in advance but is set adaptively by an acceptance test on the validation loss. The raw posterior estimate already shows good agreement with likelihood-based posteriors, and can be refined by a tail-robust fine-tuning stage and neural importance sampling~\cite{Dax:2022pxd} with the exact likelihood. This final step is not necessary if using the SBI pipeline only for efficient proposal distributions. 

We apply this pipeline to one day of data around an MBHB merger and demonstrate successful reconstruction of the posteriors both for the specific MBHB event in the LDC1-1 (Radler) data set \cite{Baghi:2022LDC,LDCRadler:2019} and for 100 injections with signal-to-noise ratios between 0.8 and 4017 (median 218). 
In both cases, we demonstrate agreement with nested-sampling results on the same data segment.
One analysis (i.e. the full pipeline in Fig.~\ref{fig:schematic} applied to one MBHB event in one day of data) takes approximately 80~minutes on a single H100 GPU.

Finally, we apply the pipeline to one day of data containing two and three overlapping MBHB signals with coalescence times 30~minutes apart. All sources are inferred jointly, with the coalescence times ordered to remove the label-switching symmetry, and the SBI posterior is corrected with the exact likelihood by a blocked Gibbs sampler. For both cases, we demonstrate that the SBI posterior, before and after this correction, agrees well with nested sampling results on the same data.

\medskip

The rest of the paper is structured as follows. In Sec.~\ref{sec:simulation} we describe the forward model that simulates the waveforms, detector response and LISA noise, define the priors on the source parameters and set up the injection for the Radler comparison. Section~\ref{sec:compression} explains how the whitened TDI data are compressed into ``chirplet tokens'' and SVD projections before they are fed into the networks. In Sec.~\ref{sec:tsfmpe}, we present the truncated sequential flow-matching posterior estimation method, followed by the tail-robust fine-tuning of the posterior estimate and its refinement with importance sampling. In Sec.~\ref{sec:injections}, we compare the results of our pipeline with and without importance sampling refinement against nested sampling results, based on a set of 100 injection studies. We do the same for the Radler MBHB in Sec.~\ref{sec:radler}. In Sec.~\ref{sec:overlap}, we extend the analysis to two and three overlapping MBHB signals. Finally, we summarise and discuss future extensions in Sec.~\ref{sec:conclusions_main}. More technical details are described in the appendices. The software to run the SBI- and NS-based analysis pipelines can be found at \url{https://github.com/orgs/lisa-falcon}, and the full set of data products is hosted at \url{https://huggingface.co/datasets/lisa-falcon/mbhb-posteriors}.

\section{MBHB waveforms and LISA response}\label{sec:simulation}

\noindent
The MBHB waveforms are generated with the aligned-spin IMRPhenomD
approximant~\cite{Husa:2015IMRPhenomD,Khan:2015IMRPhenomD}, as implemented in the
JAX waveform library \texttt{ripple}~\cite{Edwards:2023ripple}. 
The polarisations are projected onto the LISA TDI
variables with \texttt{gw\_response}~\cite{GWresponse}, assuming analytic LISA
orbits with equal arm lengths \(2.5\times10^{9}\,{\rm m}\) and first-generation
Michelson variables \(X,Y,Z\), which are combined into the orthogonal channels
\(A,E,T\)~\cite{Prince:2002TDI,TintoDhurandhar:2014}. The time dependence of the
response is included in the Fourier domain~\cite{Marsat:2018FourierResponse,Marsat:2021LISABayesianPE}.
Noise realisations are stationary and Gaussian, drawn from the analytic SciRDv1
LISA power spectral density~\cite{LISA:SciRD2018,LDCManual:2020} projected onto the same TDI channels.
We use only the \(A\) and \(E\) channels. The whole simulator is written in
JAX~\cite{JAX:2018} and runs in batches on the GPU. The nested-sampling analyses (App.~\ref{app:ns}) use the same waveform and response.

\begin{table}[!b]
    \begin{ruledtabular}
    \begin{tabular}{lcc}
        Parameter & Prior & Radler \\
        \hline
        \(\log_{10}(\mathcal{M}_c/M_\odot)\) & \(\mathcal{U}(5,\,7)\) & \(6.1886\) \\
        \(\eta\) & \(\mathcal{U}(0.05,\,0.25)\) & \(0.2188\) \\
        \(\log_{10}(D_L/{\rm Mpc})\) & \(\mathcal{U}(4,\,5.5)\) & \(4.7482\) \\
        \(\cos\iota\) & \(\mathcal{U}(-1,\,1)\) & \(-0.3394\) \\
        \(\phi_0^\dagger\) & \(\mathcal{U}(0,\,2\pi)\) & \(6.2479\) \\
        \(\Delta t_c\,[10^{-4}\,{\rm yr}]\) & \(\mathcal{U}(-6.845,\,6.845)\) & \(0\) \\
        \(\lambda\) & \(\mathcal{U}(0,\,2\pi)\) & \(3.5091\) \\
        \(\sin\beta\) & \(\mathcal{U}(-1,\,1)\) & \(0.2885\) \\
        \(\psi^\dagger\) & \(\mathcal{U}(0,\,\pi)\) & \(0.2044\) \\
        \(a_1\) & \(\mathcal{U}(-1,\,1)\) & \(0.7535\) \\
        \(a_2\) & \(\mathcal{U}(-1,\,1)\) & \(0.6216\) \\
    \end{tabular}
    \end{ruledtabular}
     \caption{Uniform priors of the eleven source parameters and the Radler
    LDC1-1 values (solar-system-barycentre frame). The parameters marked with
    \(^\dagger\) are simulated from their prior but marginalised in the posterior.}
    \label{tab:prior}
\end{table}

The Radler LDC1-1 data set~\cite{Baghi:2022LDC,LDCRadler:2019} contains approximately
486~days of data, sampled at \(\Delta t=10\,{\rm s}\), with a single MBHB. Since the SNR of the source is accumulated almost entirely in the final hours before merger,
we analyse a one-day window (\(N=8640\) time samples per channel) centred on the coalescence time of the Radler injection, and use the same window for all simulations. Simulations and
the Radler data are processed identically: they are tapered with a Tukey window, Fourier transformed, restricted to the band
\(0.44\,{\rm mHz}\le f\le13.6\,{\rm mHz}\), whitened by
\(\sqrt{4\Delta f/S_n(f)}\), and transformed back to the time domain, with unit noise variance per sample. The data are thus the whitened \(A/E\) time series
\(\bx=\bs+\bn\in\mathbb{R}^{2\times8640}\), where \(\bs\) is the noiseless signal and \(\bn\) the noise. In this band, the Radler source has an \(A/E\) SNR of 390.0,
and the 100 injections of Sec.~\ref{sec:injections} have SNRs between 0.8 and 4017, with a median of 218.

The eleven-dimensional aligned-spin parameter vector that we will infer is
\begin{equation}
\begin{split}
    \btheta = \{&\log_{10} \mathcal{M}_c,\eta,\log_{10} D_L,\cos\iota,\phi_0,\\
    &\Delta t_c,\lambda,\sin\beta,\psi,a_1,a_2\},
\end{split}
\end{equation}
where \(\mathcal{M}_c\) is the detector-frame chirp mass in solar masses,
\(\eta\) is the symmetric mass ratio, \(D_L\) is the luminosity distance in Mpc, \(\iota\) is the inclination, \(\phi_0\) is the phase at coalescence, \(\Delta t_c\) is the coalescence-time offset relative to the midpoint of the local analysis window in years, \(\lambda\) and \(\beta\) are ecliptic longitude and latitude, \(\psi\) is the polarisation angle, and \(a_1,a_2\) are the aligned-spin components. The component masses $m_1$ and $m_2$ used by the waveform generator are reconstructed from
\(\mathcal{M}_c\) and \(\eta\) according to
\begin{equation}
    \mathcal{M}_c=\frac{(m_1m_2)^{3/5}}{(m_1+m_2)^{1/5}},
    \qquad
    \eta=\frac{m_1m_2}{(m_1+m_2)^2}.
\end{equation}
All parameters have uniform priors (Table~\ref{tab:prior}) and \(\phi_0\) and \(\psi\)
are marginalised over instead of inferred. Note that 
\(\Delta t_c\), \(\lambda\), \(\sin\beta\) and \(\psi\) are LISA-frame parameters~\cite{Marsat:2021LISABayesianPE} with corresponding priors in Table~\ref{tab:prior}, which is the frame in which we simulate and train. All posteriors are shown with parameters converted back to the solar-system-barycentre frame.

\section{Data compression: tokenisation and embedding}\label{sec:compression}

\noindent
This section describes the data compression that is applied to both injected/observed and simulated data.
The whitened data \(\bx\in\mathbb{R}^{2\times8640}\) are too high-dimensional to
condition a density estimator directly, and most of the samples are dominated by
noise. Thus, before inference, we map \(\bx\) to the 130-dimensional summary
\begin{equation}
    \bm{h}(\bx)=\big[\bm{h}_{\rm tok}(\bx),\,\bm{h}_{\rm svd}(\bx)\big]\in\mathbb{R}^{66+64},
    \label{eq:summary}
\end{equation}
which concatenates two complementary representations of the data. The first,
\(\bm{h}_{\rm tok}\), is computed by a transformer from a set of local chirplet tokens,
which describe the track of the signal in the time--frequency plane, from the slowly
evolving inspiral to the merger. The second, \(\bm{h}_{\rm svd}\), is a linear
projection of \(\bx\) onto a basis of the signal space, which retains the coherent
amplitude and phase information of the whole waveform. Both parts are learned during
the training of the posterior estimator of Sec.~\ref{sec:tsfmpe}. 

\subsection{Chirplet tokens}\label{sec:tokens}

\begin{figure}[t]
    \centering
    \includegraphics[width=\columnwidth]{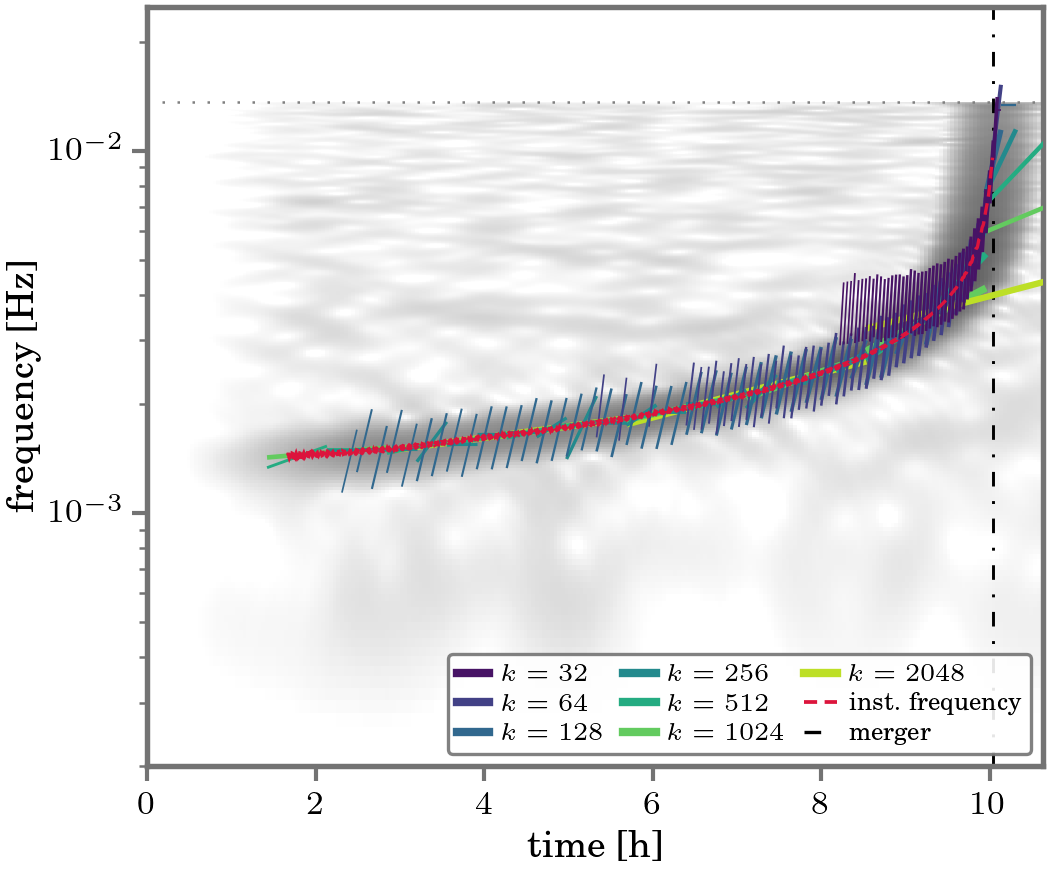}
    \caption{Chirplet tokenisation. The grey scale is the spectrogram of the whitened data \(\bx\), summed over the \(A\) and \(E\) channels; the red dashed curve is the instantaneous frequency of the signal, the dash-dotted line the merger and the dotted line the upper edge of the analysis band. The 192 tokens are drawn as segments from \((t_{\rm start},f_{\rm start})\) to \((t_{\rm end},f_{\rm end})\), coloured by the scale \(k\), with a line width that increases with the score.}
    \label{fig:tokenizer_chirplets_small}
\end{figure}

\noindent The chirplet tokeniser\footnote{\url{https://github.com/cweniger/fuge}} analyses the data in the time-frequency domain at seven dyadic time scales, i.e.\ at window
lengths of \(k=32,64,\dots,2048\) samples (5.3~min to 5.7~h).  At each scale, the
\(A\) and \(E\) series are divided into Hann windows of length \(k\) with a hop of
\(k/2\). In each window, the tokeniser identifies the chirplet with exponentially evolving frequency $f(t) = f_c e^{\beta t}$ which has the best overlap (highest score $S$) with the data, see App.~\ref{app:tokenizer} for details. This defines one token per window, consisting of 13 numbers: its score $S$, which is a measure of the scalar product between the data and the template, see Eq.~\eqref{eq:joint_amplitude}; the
start and end times \(t_{\rm start}\) and \(t_{\rm end}\) of its span; the frequencies
\(f_{\rm start,end}=f_c\,e^{\mp\beta/2}\) of the best-matching chirp at these times; and the
amplitudes and phases of both channels at \(t_{\rm start}\) and \(t_{\rm end}\). These tokens
match not only the time-frequency track of the signal, but also take into account the
phase information. For every day of data analysed, only the highest scoring 192 tokens are retained. This choice of token number reflects a trade off between information preservation and training efficiency. Higher harmonics could be accounted for by retaining several high-scoring tokens per window.

This process is visualised in Fig.~\ref{fig:tokenizer_chirplets_small}. It shows how, depending on the window size, the chirplets follow the signal track very well, or `overshoot'. If the window is long compared to the frequency evolution of the signal, the chirplet approximation (linear in the log-space shown) breaks down, as visible from the yellow and green tracks close to the merger, which are flatter than, and fall below, the signal track. If the window becomes too short, i.e.\ contains only a few signal cycles, the chirp rate $\beta$ is no longer resolved, but the chirplet still recovers relevant information on the (central) frequency. The score is then almost independent of $\beta$, and in practice its maximum lies at the upper edge of the grid $\beta\in[0,0.4]$, so that these tokens return $\beta=0.4$. This is the case for the steep blue short lines covering the inspiral phase. If the window becomes even shorter than the inverse frequency, no relevant information can be extracted, which is reflected in a low score. This explains, together with the low signal amplitude in the early inspiral and the selection of the 192 highest-scoring tokens, why the chirplets recovered from the shorter windows do not extend to the early inspiral phase. 

The chirplet token set is deliberately overcomplete, redundantly covering the signal track across scales and also capturing noise, so that no relevant signal information is lost before the learned embedding.
Overlaying windows of different lengths as described above capture the same signal multiple times. We found that increasing the minimum or reducing the maximum window sizes reduces precision in our results.   

The windowing procedure described above yields 1058 windows in a one-day data segment, of which the 192 tokens with the highest scores are kept. Each token is mapped to a feature vector of fixed length, resulting in 161 features per token. They are processed by a transformer encoder~\cite{Vaswani:2017Attention} resulting in \(\bm{h}_{\rm tok}\in\mathbb{R}^{66}\), see App.~\ref{app:tokenizer} for details.

\subsection{Singular value decomposition}\label{sec:svd}

\noindent
The second part of the summary is a singular value decomposition of the data (see also e.g.~\cite{Green:2020dnx,Dax:2021RNPE}). We define a basis \(\bm{v}_1,\dots,\bm{v}_{64}\) as the leading right-singular vectors of the matrix whose rows are the noiseless signals \(\bs\), flattened over both channels. The coefficients of \(\bm{h}_{\rm svd}\) are
\begin{equation}
    h_{{\rm svd},i}(\bx)=\frac{\sqrt{\lambda_i}}{\lambda_i+\sigma^2}\;\bm{v}_i\cdot\bx,
    \qquad i=1,\dots,64,
    \label{eq:wiener}
\end{equation}
with \(\lambda_i\) the mean squared projection of $\bm s$ onto
\(\bm{v}_i\) and \(\sigma^2\) the noise variance per sample. Thus, signal-dominated directions (\(\lambda_i\gg\sigma^2\)) have coefficients of order unity and noise-dominated directions are suppressed by a Wiener gain factor. Because the training simulations are increasingly concentrated in the current proposal region, the basis follows the
signals of that region; it is updated as a streaming singular value decomposition (SVD) while the summary network is trained.
App.~\ref{app:svd} details the construction and streaming update of the basis.

\section{Distributed sequential simulation-based inference}\label{sec:tsfmpe}

\noindent Each round of the truncated sequential flow-matching posterior estimation contains three steps: i) forward modelling and data compression, leading to a summary network (see the previous section), ii) training a conditional flow for the posterior $q_c$ and a marginal flow for the proposal $q_m$ (based on \cite{Lyu:2025dynamicSBI}), and iii) a reassessment of the proposal region leading to either contraction, expansion, or holding in the next round. The number of rounds is not fixed in advance, but set by the validation loss of the conditional flow: a round ends once this loss stops improving, the round is accepted if the conditional flow improves on its best previous version, and training concludes after 10 consecutive rounds without such an improvement. See Fig.~\ref{fig:schematic} for an overview. The details of the training, i.e.\ the flow-matching objective, the conditional and marginal flows, the regions, the rounds and the simulation buffer, are given in App.~\ref{app:rounds}, where Table~\ref{tab:pipeline} summarises the complete pipeline with all settings. The final output of this procedure is labelled `SBI' in the plots which follow.

As we will see, this SBI result yields posterior regions which are already very accurate. As a final improvement, we implement a tail-robust fine-tuning, in which a new conditional flow is trained from scratch on simulations from a proposal with wider tails and a nearly uniform central region. This is followed by importance sampling with the exact likelihood, using the fine-tuned flow as the proposal; following Ref.~\cite{Dax:2022pxd}, we call this neural importance sampling (NIS), where `neural' refers only to the proposal, while the reweighting itself is standard self-normalised importance sampling. Its effective sample size (ESS) measures how closely the proposal flow approximates the exact posterior.

In this section we describe the remaining key ingredients of this procedure, in particular the adaptation of the proposal region and the resampling procedure in the final step.

\begin{figure*}[t]
    \centering
    \includegraphics[width=\textwidth]{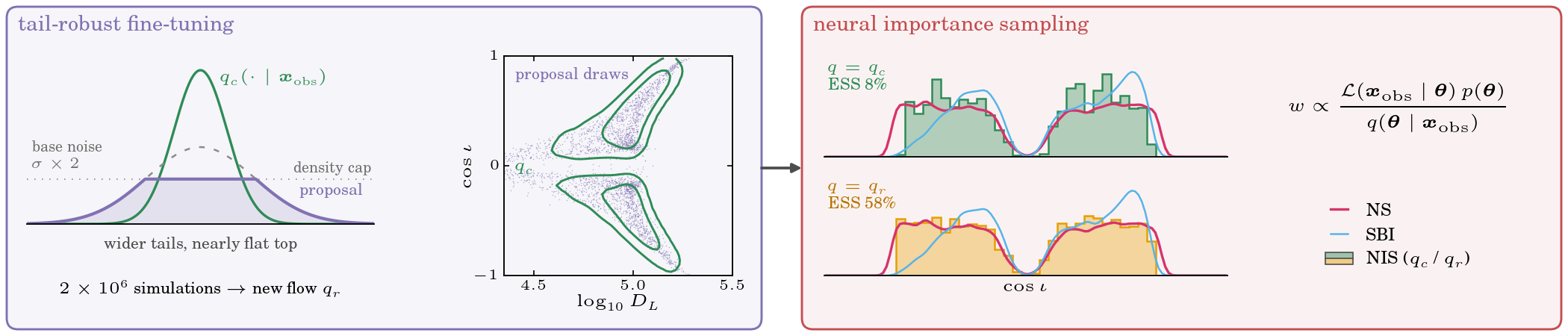}
    \caption{Tail-robust fine-tuning (left) and neural importance sampling (right). Left: proposal draws for the fine-tuning, built from \(q_c(\cdot\mid\bxobs)\) by widening its base noise (dashed) and capping its density, projected onto \((\log_{10}D_L,\cos\iota)\), with the \(1\sigma\) and \(2\sigma\) contours of \(q_c\); a new flow \(q_r\) is trained on simulations from this proposal. Right: weighted \(\cos\iota\) marginals with \(q_c\) (top, ESS 8.3\%) and \(q_r\) (bottom, ESS 57.8\%) as proposal, compared with the SBI (sky blue) and nested-sampling (NS, magenta) posteriors. All panels show the Radler analysis of Sec.~\ref{sec:radler}.}
    \label{fig:schematic_2}
\end{figure*}

\subsection{Region ladder}\label{sec:ladder}
\noindent The region ladder (see Fig.~\ref{fig:schematic}) contains two nested regions, an inner region
\(I\) and an outer region \(O\supset I\), and a stack of previously used wider regions.
After every round, the mass \(m_{\rm out}\) of the current conditional flow outside
\(I\) is estimated by drawing directly from it. The ladder then takes one of three steps:
\begin{itemize}
    \item \emph{Contract} if the 4$\sigma$ region of the conditional flow is at least 20$\%$ smaller than \(I\) in prior volume. \(O\) is pushed onto the stack of previously used wider regions, \(I\) becomes the new \(O\), and this \(4\sigma\) region becomes the new \(I\).
    \item \emph{Expand} if $m_\text{out}$ exceeds the tail mass beyond 3$\sigma$ of a Gaussian ($2.7\times10^{-3}$). \(I\) becomes \(O\), and \(O\) is replaced by
    the region last added to the stack (or the prior if the stack is empty).
    \item \emph{Hold}, i.e. keep \(I\) and \(O\) fixed, otherwise.
\end{itemize}
Expansion is triggered at \(3\sigma\) confidence, whereas contraction requires a candidate region at \(4\sigma\) confidence that reduces the prior volume of \(I\) by at least 20\%. This hysteresis prevents the
regions from oscillating when the posterior estimate lies close to a flow region boundary.
The proposal of the next round is the prior truncated to \(O\) rather than to \(I\), so
that the training data extend beyond the region that must contain the posterior.
Draws from the truncated prior are obtained by importance sampling: draws of the
marginal flow that fall inside \(O\) are weighted by \(p(\btheta)/q_m(\btheta)\), where \(p(\btheta)\) is the prior of Table~\ref{tab:prior}, and
resampled without replacement. Over the course of a run, the prior volume of the
proposal region typically decreases by many orders of magnitude.  In contrast to
sequential neural posterior estimation with general proposals~\cite{Greenberg:2019APT},
neither the loss nor the estimated density needs a correction, and
the conditional flow estimates the posterior directly.

\subsection{Fine-tuning the posteriors}\label{sec:final_step}
\noindent In the final step, we improve and validate the posteriors obtained with the round-based truncated sequential flow matching by (i) tail-robust fine tuning and (ii) neural importance sampling, see Fig.~\ref{fig:schematic_2}.
For (i), a new conditional flow $q_r$, conditioned only on the SVD projections \(\bm{h}_{\rm svd}\) (App.~\ref{app:refine}), is trained from scratch on \(2\times10^6\) simulations from a proposal distribution obtained by widening the base noise of the final conditional flow \(q_c(\cdot\mid\bxobs)\) by a factor of 2 and capping its density at its 30\% quantile (Fig.~\ref{fig:schematic_2}). This proposal covers the tails without oversampling the central region. We call this stage fine-tuning because it adapts the posterior estimate from the round-based truncated sequential flow-matching to the observation, and tail-robust because the new proposal distribution has wider tails.

Subsequently, in (ii), we apply a final correction using NIS, which has also been used to correct amortised MBHB posteriors~\cite{Spadaro:2026DINGOLISA,Srinivasan:2026bcz}.  Draws
\(\btheta_j\sim q(\btheta\mid\bxobs)\), \(j=1,\dots,N\), from a proposal flow \(q\) are given
the weights
\begin{equation}
    w_j=\frac{\mathcal{L}(\bxobs\mid\btheta_j)\,p(\btheta_j)}{q(\btheta_j\mid\bxobs)},
    \label{eq:nis_weights}
\end{equation}
where \(\mathcal{L}\) is the Whittle likelihood of the whitened data, marginalised
numerically over \(\phi_0\) and \(\psi\) (Appendix~\ref{app:refine}). The quality of the
proposal is measured by the sampling efficiency
\begin{equation}
    \epsilon=\frac{\mathrm{ESS}}{N}=\frac{\big(\sum_j w_j\big)^2}{N\sum_j w_j^2},
    \label{eq:ess}
\end{equation}
where ESS is Kish's effective sample size~\cite{Kish:1965SurveySampling}; we quote it as a percentage of \(N\).
Across the 100 injections discussed in the next section, we obtain a median importance-sampling efficiency of 16.7\% (between 1.4\% and 91.6\%). When analysing the Radler MBHB data, we reach 57.8\%. These high values indicate that this likelihood based resampling only serves as a relatively minor adjustment of the posterior regions, while the SBI pipeline already provides an accurate and precise zoom-in on the relevant parameter region.

\section{Injection studies}\label{sec:injections}

\begin{figure*}[t]
\begin{center}
    \includegraphics[width=\textwidth]{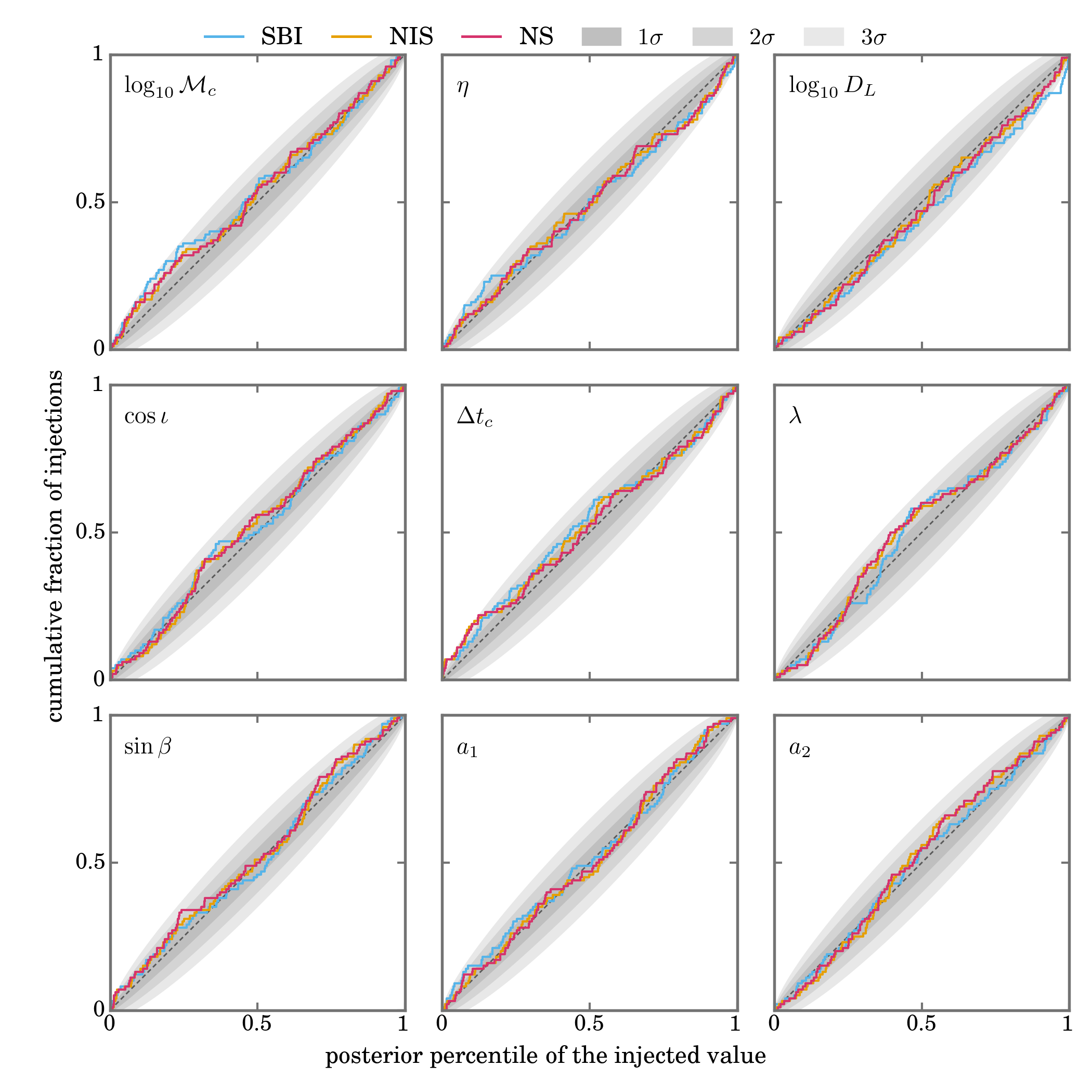}
    \captionof{figure}[P--P plots for the 100 injections]{P--P plots of the marginal posteriors for the 100 injections: the cumulative fraction of injections whose injected value lies below a given posterior percentile, for the SBI (sky blue), neural importance-sampling (NIS, orange) and nested-sampling (NS, magenta) posteriors. Calibrated posteriors follow the diagonal (grey dashed); the grey bands show the \(1\sigma\), \(2\sigma\) and \(3\sigma\) expected scatter. \(\phi_0\) and \(\psi\) are marginalised.}\vspace*{-12pt}
    \label{fig:pp_plot}
\end{center}
\end{figure*}

\noindent
We validate our pipeline with a series of 100 injections using the prior ranges of Tab.~\ref{tab:prior}. Coverage plots for all nine reconstructed parameters, see Fig.~\ref{fig:pp_plot}, demonstrate that the posterior regions recover the injected values with the expected significance. This is a necessary condition to indicate that our posteriors accurately extract the available statistical information without being overconfident.

Figure~\ref{fig:pp_plot} displays this information in probability-probability (P--P) plots, comparing the cumulative distribution functions of the injections and posteriors. For each parameter and injection, the posterior percentile of the injected value is the fraction of posterior draws below it, with the draws weighted by their importance weights for NIS; for calibrated posteriors and injections drawn from the prior, these percentiles are uniformly distributed. We show both the output from the round-based truncated sequential flow matching (labelled SBI in sky blue) as well as the refined results after tail-robust fine tuning and neural importance sampling (labelled NIS in orange). Within the expected binomial scatter of 100 injections (grey \(1\sigma\), \(2\sigma\) and \(3\sigma\) bands), the results for all nine reconstructed parameters agree well with the target value, shown by the diagonal dashed line in each panel. To quantify this, we test the percentiles of each parameter for uniformity with a Kolmogorov--Smirnov test and combine the nine $p$-values with Fisher's method, which gives combined $p$-values of 0.37 for SBI and 0.82 for NIS (and 0.71 for the NS posteriors discussed below).

Furthermore, we validated our pipeline against nested-sampling (NS) posteriors, obtained with the same forward model, on the same 100 injections. These are labelled as NS in magenta in Figure~\ref{fig:pp_plot}. The NS posteriors are computed on the GPU with nested sampling~\cite{Skilling:2006gxv} with differential-evolution moves~\cite{Alvey:2026wpg}, using relative binning~\cite{Zackay:2018qdy} and a final reweighting with the exact likelihood (see App.~\ref{app:ns} for details and for the cost of these runs), in line with recent GPU-accelerated classical inference for ground-based detectors~\cite{Yallup:2026nqc,Alvey:2026jwn}. We find that the raw output from the round-based SBI pipeline produces posteriors that are already close to those obtained with NS, and in particular correctly zoom in on the relevant (multimodal) parameter regions. The fine-tuning step leads to posteriors which agree excellently with the NS results in all cases, including the low-SNR injections, whose posteriors are themselves broad: below an SNR of approximately 100, the sky position stays close to its prior, and below about
10, all parameters are only weakly constrained. The SNR and ESS values of all 100 injections are listed in Tab.~\ref{tab:injections} in App.~\ref{app:injections}. The full set of injection parameters, as well as all posterior distributions for both methods, are available at \url{https://huggingface.co/datasets/lisa-falcon/mbhb-posteriors}, which also provides the complete posterior comparisons and the posterior samples for every injection.

\section{Radler LISA Data Challenge}\label{sec:radler}

\begin{figure*}[t]
\begin{center}
    \includegraphics[width=0.99\textwidth]{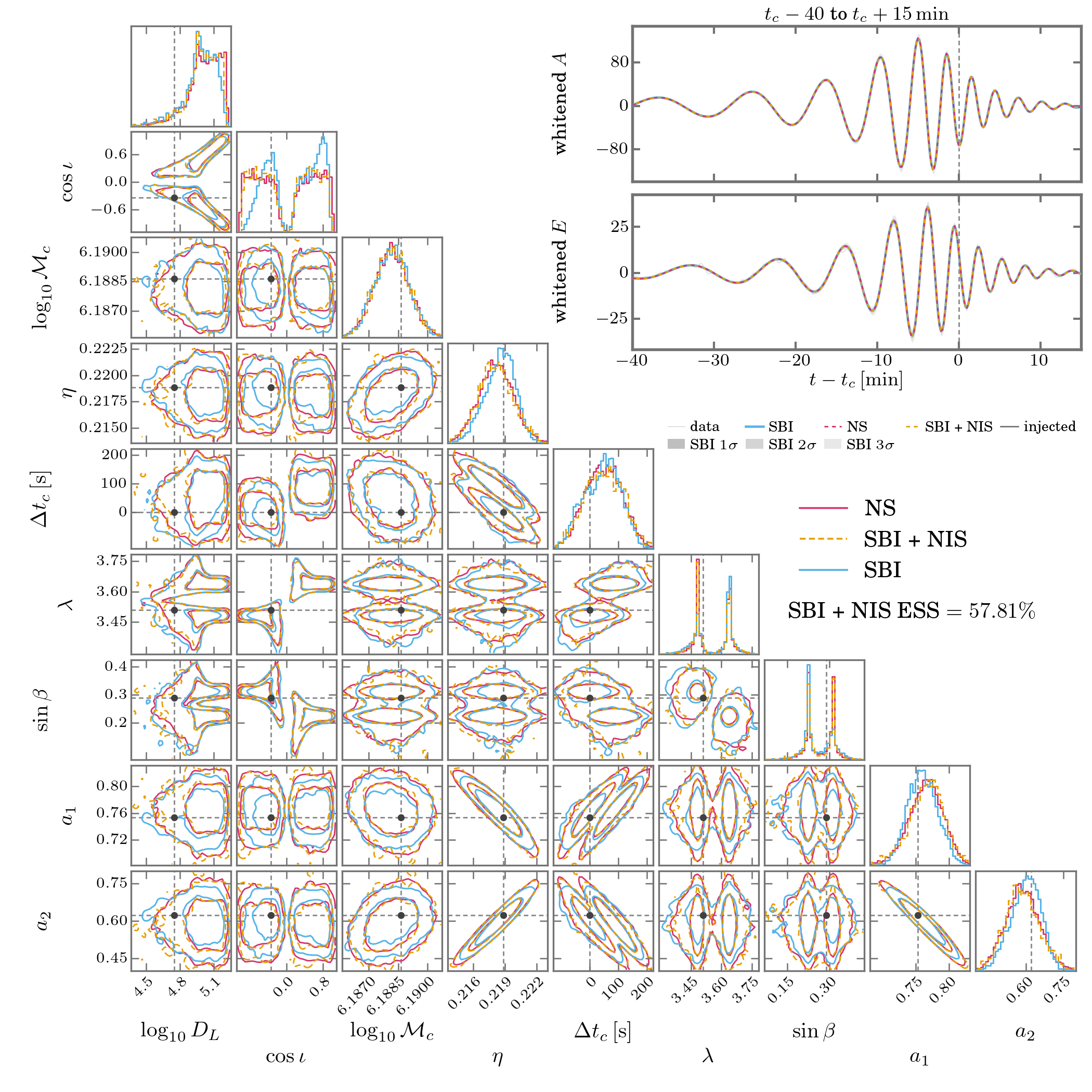}
    \captionof{figure}[Radler posteriors from one-day SBI, NIS and NS]{Posteriors for the MBHB source of the Radler data set (LDC1-1). The corner plot shows one-dimensional marginals and 68.3\% and 95.4\% credible contours of the SBI (sky blue, solid), SBI\,+\,NIS (orange, dashed) and NS (magenta, solid; four runs pooled) posteriors in the solar-system-barycentre frame. Grey lines mark the true parameters; \(\Delta t_c\) is relative to the centre of the one-day segment; \(\phi_0\) and \(\psi\) are marginalised. Upper right: whitened \(A\) and \(E\) data (light grey) and injected signal (dark grey) around coalescence (vertical dashed line), with the \(1\sigma\), \(2\sigma\) and \(3\sigma\) bands of the signals reconstructed from the SBI draws and the median reconstructions from the SBI, SBI\,+\,NIS and NS posteriors.}\vspace*{-12pt}
    \label{fig:radler_posterior}
\end{center}
\end{figure*}

\noindent
As a proof of principle, we apply the pipeline described above to the MBHB in the Radler LISA Data Challenge~\cite{Baghi:2022LDC,LDCRadler:2019}, clipping the observational data to one day around the merger. The SBI pipeline runs for 67 rounds and requires \(2.4\times10^{5}\) simulations; the
region ladder contracts 37 times, expands twice and holds 28 times, and the prior volume
of the proposal region decreases by approximately 15 orders of magnitude within the first 40
rounds. The final NIS posterior has a sampling efficiency of 57.8\%.

Fig.~\ref{fig:radler_posterior} shows the recovered posterior estimates, together with the injected and recovered waveforms. The recovered waveforms are reconstructed from all 5\,000 SBI draws and from 500 NIS draws resampled according to their weights, with \(\phi_0\) and \(\psi\) of each draw drawn from their conditional posterior on a grid.
For comparison, we also show the NS posterior (four independent runs of 4\,000 equally weighted samples each, pooled). The output from the SBI pipeline (sky blue), the refined version including tail-robust fine-tuning and importance sampling (orange, dashed) and the nested sampling results (magenta) agree closely. They all recover the expected multimodal structure of two sky modes in \((\lambda,\sin\beta)\), each associated with one of the two branches in \((\log_{10}D_L,\cos\iota)\).
The SBI pipeline delivers an accurate zoom-in on the relevant parameter region; adding the NIS step yields results that are essentially indistinguishable from the NS results.
The high quality of the raw SBI output allows for two possible avenues. On the one hand, it can serve as a proposal distribution for a likelihood based method (e.g.\ the NIS step in our framework), illustrating the benefits of combining likelihood-free and likelihood-based methods. On the other hand, in more complex cases in which the likelihood is not known, it may serve as a stand-alone result.

Our focus on a one-day data span is motivated by the SNR distribution, which accumulates almost entirely in the final hours before merger, as well as by the fact that longer data segments will be contaminated with many other sources. We stress that this is a choice, and not a fundamental limitation of the SBI method.

\section{Overlapping signals}\label{sec:overlap}

\begin{figure*}[t]
\begin{center}
    \includegraphics[width=\textwidth]{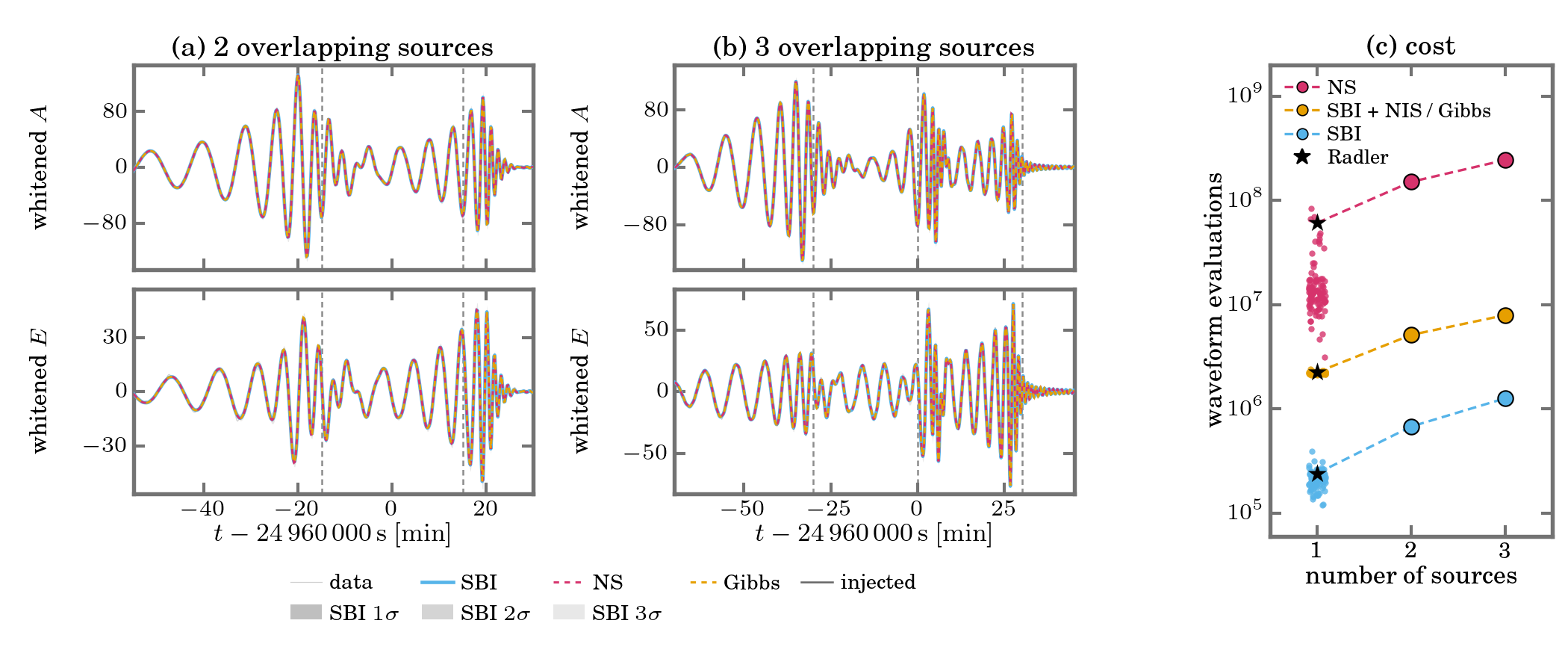}
    \captionof{figure}[Overlapping MBHB signals: waveform reconstruction and cost]{Overlapping MBHB signals in one day of data. (a), (b): waveform reconstruction for two and three signals with coalescence times 30~min apart (vertical dashed lines), shown as in Fig.~\ref{fig:radler_posterior}, with the median reconstructions from the SBI (sky blue), NS (magenta) and Gibbs (i-SIR) (orange) posteriors. (c): cost in waveform evaluations versus the number of sources, for the SBI training (sky blue), SBI including the likelihood-based correction (SBI\,+\,NIS / Gibbs, orange) and one NS run (magenta). For one source, the points show the 100 injections and the star Radler; the dashed lines connect Radler to the two- and three-source analyses.}
    \label{fig:3sources}
\end{center}
\end{figure*}

\noindent
As a final demonstration of the SBI pipeline's flexibility, we apply it to several overlapping MBHB signals. The resulting waveform reconstructions are shown in Fig.~\ref{fig:3sources}. We show two and three overlapping MBHB signals as examples, with coalescence times that are 30 minutes apart and individual signal SNRs of 390 and 306 (two sources) and of 390, 306 and 319 (three sources). The corresponding corner plot for the posterior regions of all 18 (27) source parameters can be found at \url{https://huggingface.co/datasets/lisa-falcon/mbhb-posteriors}. A reduced version, with four parameters (\(\log_{10}\mathcal{M}_c\), \(\cos\iota\), \(\lambda\), \(\sin\beta\)) for each source for both cases are shown in App.~\ref{app:multi_source}. As anticipated from the high quality waveform reconstruction in Fig.~\ref{fig:3sources}, the parameter reconstruction is excellent and agrees extremely well with an NS analysis of the same system.

We stress that this analysis was performed with minimal modifications to the existing pipeline. The pipeline is distributed over the sources: each source \(l\) has its own estimator node, with its own flow \(q_c(\btheta_l\mid\bx)\), embedding network, and proposal-region ladder. All \(N\) nodes are trained on the same simulations, with every source parameter drawn from the current proposal region of its node and the \(N\) signals are added to one noise realisation. Thus, each node learns the marginal posterior of its own source, conditioned on the full data, while the joint posterior, including the correlations between the sources, is obtained in the final step described below. Apart from the number of nodes, only the data embedding was enlarged: every node uses \(64N\) instead of 64 SVD components, and the tokeniser retains up to \(N\) tokens per window (256 and 320 tokens in total for two and three sources, instead of 192), while the transformer of every node keeps its 11 queries for one source. This requires the number of sources \(N\) to be known in advance, since it sets the number of nodes and the embedding size. Inferring \(N\), e.g.\ by comparing the evidence of analyses with different \(N\), a trans-dimensional extension or a separate search stage, is left to future work. All sources have the same prior ranges,
and the sources are labelled in the order of their coalescence times, \(t_{c,1}<\dots<t_{c,N}\), which removes the label-switching symmetry without making assumptions on when the binaries merge. Every node has the same uniform prior on its coalescence time in the full \(\pm6\)~h window, and draws that violate the ordering are rejected, both for the simulations and for the posterior samples, so that the joint prior of the coalescence times is uniform on the ordered set \(t_{c,1}<\dots<t_{c,N}\).

For $N > 1$ overlapping sources, importance sampling of the joint \(9N\)-dimensional posterior becomes inefficient. In addition, every node of the distributed SBI stage provides only the marginal posterior of its own source, so that SBI draws of different sources are independent and lack the correlations between the overlapping signals. We therefore replace NIS with a blocked Gibbs sampler, as used in LISA global fits~\cite{Littenberg:2023xpl,Katz:2024oqg,Deng:2025wgk}, in which each source is updated in turn by an iterated sampling--importance--resampling (i-SIR) step~\cite{Tjelmeland:2004MultiProposal,Andrieu:2018iSIR}. In each step, one source \(l\) is updated while the other sources are held at their current values in the chain. Subtracting their signals from the data leaves a residual that, apart from noise, contains only source \(l\). A conditional flow, trained for source \(l\) on single-source simulations around its SBI posterior, proposes several candidate parameters given this residual, and the i-SIR step selects among them and the current state according to the exact likelihood; such learned proposals are similar to flow-based global MCMC kernels~\cite{Samsonov:2022Ex2MCMC}. We refer to this sampler as Gibbs (i-SIR). Like NIS, it starts from the SBI posterior and corrects it with the exact likelihood, here recovering the joint posterior of all sources, but it yields unweighted, correlated samples. Their quality is quantified by the MCMC ESS \(N_{\rm s}/\tau_{\rm int}\)~\cite{Sokal:1997MonteCarlo,Goodman:2010Ensemble}, with \(N_{\rm s}\) the number of samples and \(\tau_{\rm int}\) the integrated autocorrelation time, which is not directly comparable with the importance-sampling ESS of Eq.~\eqref{eq:ess}. Details are given in App.~\ref{app:multi_source}.

The required number of simulations increased from \(2.4\times10^5\) (Radler; median \(2.2\times10^5\) over all single-source analyses) to \(6.8\times10^5\) and \(1.3\times10^6\) for two and three overlapping sources, showing a very favourable scaling with the number of sources, see Fig.~\ref{fig:3sources}. Over the same range, the number of likelihood calls for one NS run grew from \(6.1\times10^7\) (Radler; median \(1.3\times10^7\) over the injections) to \(1.5\times10^8\) and \(2.5\times10^8\). Including the likelihood-based correction (NIS for one source and Gibbs (i-SIR) for two and three sources), the full SBI pipeline requires \(2.2\times10^6\), \(5.1\times10^6\) and \(8.0\times10^6\) waveform evaluations for one, two and three sources, respectively, where the single-source value is the median over all analyses. This is about 6 times fewer than one NS run for a single source, and about 30 times fewer for two and three sources. For one source, the total consists of the SBI training, the \(2\times10^6\) simulations of the fine-tuning and the \(10^4\) likelihood calls of NIS. For \(N=2\) and 3 sources, it consists of the SBI training, \(10^6\) simulations per source to train the proposal flows of the Gibbs (i-SIR) sampler, and the \(512\times300\times8\times N\) likelihood calls of its chains (512 chains, 300 sweeps and 8 candidates per update). These numbers should be taken as indicative since we only analysed a single example for each case with 2 and 3 signals, which had relatively large SNRs. Further optimisation, both for overlapping and isolated sources, is very likely possible. Nevertheless, these results are very encouraging given the complexity of the full LISA data analysis challenge, as they show the flexibility and robustness of the pipeline. This will become important as we include additional source classes (such as EMRIs and galactic binaries) as well as allowing for the presence of unknown unknowns which may arise in the real data.

\section{Conclusions and Outlook}\label{sec:conclusions_main}

\noindent
We have presented a truncated sequential flow-matching posterior estimation pipeline for MBHBs in LISA, built on the Falcon framework.\footnote{
Falcon implements the ideas of dynamic SBI~\cite{Lyu:2025dynamicSBI} in a distributed computing setting using ray~\cite{moritz2018ray}, and is available at \url{https://github.com/cweniger/falcon}.} Applied to one day of data around the merger, it yields calibrated posteriors for 100 injections with SNRs between 0.8 and 4017, in agreement with nested sampling, and recovers the multimodal posterior of the Radler MBHB in approximately 80~minutes on a single H100 GPU.

A key ingredient for the success of the pipeline is a proposal region that can expand or contract during training, meaning that an overconfident intermediate distribution is corrected in later rounds rather than propagated. Furthermore, because the data summary is learned from simulations, it does not require tuning to a particular source. By simply increasing the number of SVD components and tokens used in the embedding, as well as ordering the coalescence times, the same pipeline jointly infers two and three overlapping MBHBs with a moderate increase in the number of simulations. This makes it a natural MBHB module for the LISA global fit~\cite{Littenberg:2023xpl,Strub:2024kbe,Katz:2024oqg,Deng:2025wgk}: the blocked Gibbs sampler used here, which updates each source with a flow conditioned on the residual data, has the same structure as the source-by-source updates of global-fit pipelines. SBI methods for Galactic binaries~\cite{Korsakova:2024sut,Delmond:2026wik,Sartor:2026_261130872}, EMRIs~\cite{Cole:2025sqo} and the stochastic background~\cite{Alvey:2023npw,Alvey:2024uoc} could be combined with it in the same way.

The raw SBI posterior already agrees closely with NS and is therefore an efficient proposal for likelihood-based methods, for importance sampling~\cite{Dax:2022pxd} (58\% efficiency for the Radler MBHB), as well as for MCMC~\cite{Samsonov:2022Ex2MCMC,Liang:2026FluxMC}, as in our Gibbs sampler. Where the likelihood is unknown or too costly, e.g.\ for glitches~\cite{Spadaro:2023Glitch} or data gaps~\cite{Mao:2025xkg,Burke:2025bun,Burke:2026rjq} it can serve as a stand-alone result, since only forward simulations are required.

The next step is to apply this setup to the most recent LISA data challenge, Mojito Light~\cite{Babak:2026Mojito}, which includes multiple source types. Since the sequential stage needs only \(\mathcal{O}(10^5)\) waveform evaluations, more complete but more expensive waveforms with higher harmonics~\cite{London:2018PhenomHM,Santini:2026phentax} become affordable; these should simplify the inference, as higher harmonics break the sky-position and distance--inclination degeneracies~\cite{Marsat:2021LISABayesianPE}. Second-generation TDI~\cite{TintoDhurandhar:2014,Hartwig:2021ClockJitter} and realistic orbits only change the simulator, not the inference pipeline.

Finally, we have assumed that the merger has been located to within \(\pm6\)~h and that the number of sources is known. Existing searches rely on matched filtering and stochastic sampling~\cite{Cornish:2020vtw,Katz:2022Pipeline,Weaving:2023fji} or deep learning~\cite{Ruan:2023DeepLearningMBHB,Houba:2024mqj}. Since the chirplet tokens trace signal tracks without a template bank, applying the pipeline to sliding windows, combined with a simulation-based comparison of the number of sources, is a natural route towards an SBI search and a plausible end-to-end SBI analysis pipeline.

\medskip\noindent\emph{Code availability and development.}--- The SBI code is available at \url{https://github.com/lisa-falcon/falcon-mbhb-sbi}, the nested-sampling code at \url{https://github.com/lisa-falcon/mbhb-ns}, and all posterior samples at \url{https://huggingface.co/datasets/lisa-falcon/mbhb-posteriors}. AI coding agents, predominantly Claude Opus 5.5 and Codex, were used extensively in this work. They were used to implement and test the components of the SBI pipeline, the chirplet tokeniser and the nested-sampling analyses, to explore a much wider range of settings than would otherwise have been feasible, to generate figures and to assist with drafting and editing of the appendices. Code, results and text generated by AI were subsequently reviewed by the authors, who take full responsibility for the content of this paper. 

\vspace*{12pt}
\section*{Acknowledgments}

\noindent
The authors are very grateful for the Radler LISA Data Challenge MCMC posterior samples from Sylvain Marsat and John Baker that were shared via private communication and used as a baseline comparison during the development of the pipeline. The authors also thank Stas Babak for helpful conversations during the course of this work. HL acknowledges support from the China Scholarship Council (CSC). The work of MP is supported by the Comunidad de Madrid under the Programa de Atracción de Talento Investigador with number 2024-T1TEC-31343 and by the Spanish Ministerio de Ciencia, Innovación y Universidades (MICIU) / Agencia Estatal de Investigación (AEI) under project PID2025-173920NA-C22. JA is supported by a fellowship from the Kavli Foundation.

\bibliography{main}

\appendix

\section{Chirplet tokeniser and token embedding}\label{app:tokenizer}

\noindent
This appendix describes the chirplet tokeniser of Sec.~\ref{sec:tokens} and the network that
embeds its tokens. The tokeniser has no trainable parameters and is applied in the same way
to the data \(\bx\) of every simulation and to \(\bxobs\).

\begin{figure*}[t]
    \centering
    \includegraphics[width=\textwidth]{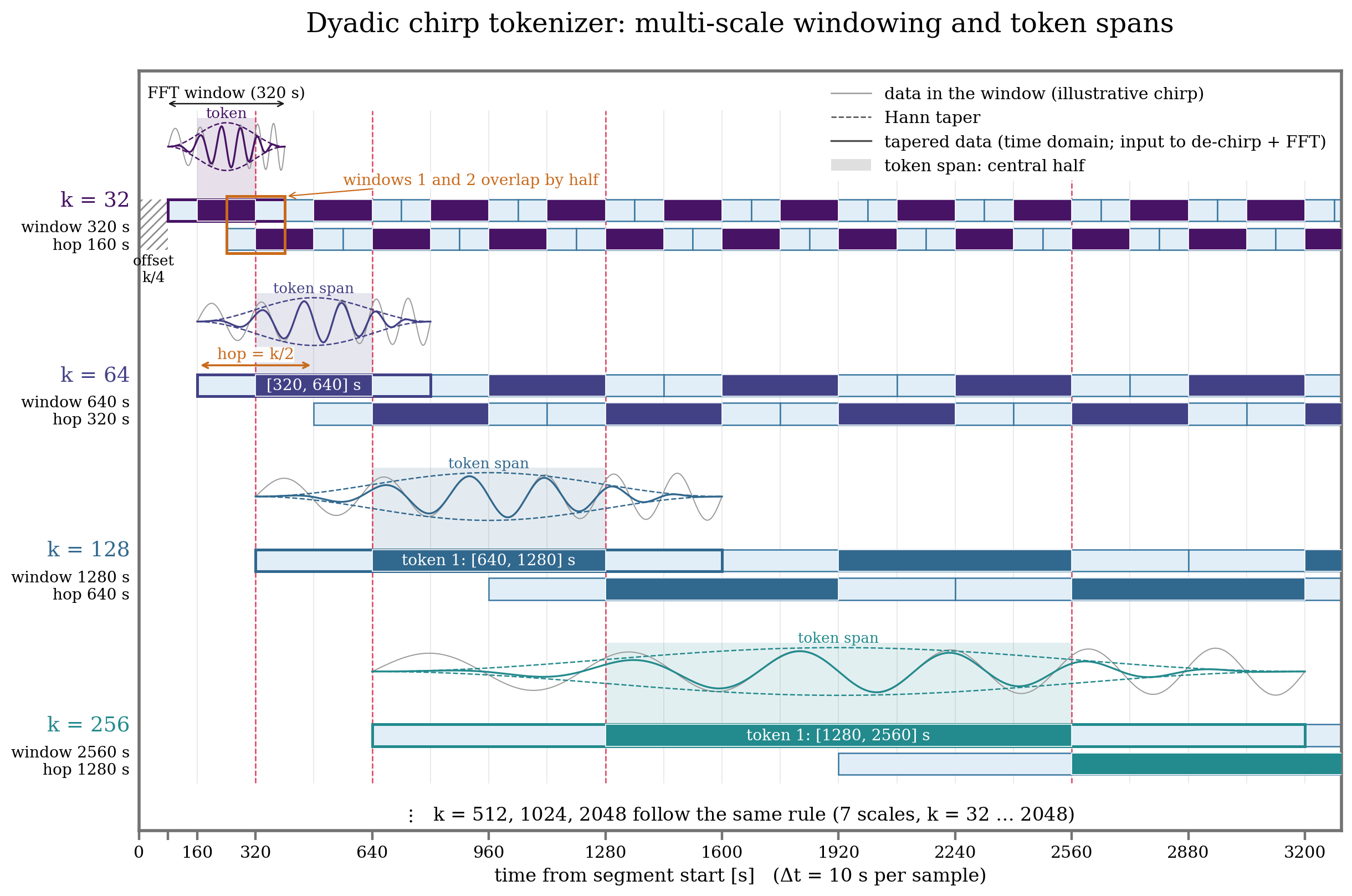}
    \caption{Multi-scale windowing of the chirplet tokeniser for the first \(3\,300\)~s of the one-day segment. At each scale \(k\), the whitened \(A/E\) series is divided into windows of length \(k\) (boxes, drawn on two alternating rows) with a hop of \(k/2\); the first window starts at sample \(k/4\) (hatched). For the first window of each scale (bold outline), the curves show an illustrative chirp segment (grey), the Hann taper (dashed) and the tapered segment (solid). Each token describes only the central half of its window (shaded band and coloured bars). Grey vertical lines mark the span boundaries at \(k=32\); red dashed lines mark where the first span at scale \(2k\) begins. Only \(k\le256\) is shown.}
    \label{fig:tokenizer_windowing}
\end{figure*}

\textit{Windows.} At scale \(k\), window \(w=0,1,\dots\) covers the samples
\([k/4+wk/2,\,k/4+wk/2+k]\) of the one-day segment (Fig.~\ref{fig:tokenizer_windowing}). The
Fourier transform uses the whole window, but the token describes only its central half,
the samples \([(w+1)k/2,\,(w+2)k/2]\), i.e.\ \(t\in[-\tfrac12,\tfrac12]\) in terms of the
in-window time \(t\in[-1,1]\). Starting the first window at sample \(k/4\) places all span
boundaries at multiples of \(k/2\). The token spans of one scale therefore tile the segment
without overlap, and the span boundaries of scale \(2k\) are also boundaries of scale \(k\).
The seven scales \(k=32,\dots,2048\) give 538, 268, 133, 66, 32, 15 and 6 windows, i.e.\
1058 in total.

\textit{De-chirping.} Close to merger, the frequency of an MBHB signal changes appreciably
within a window, so that a plain Fourier transform spreads its power over several
frequency bins. Thus, we apply a transformation that compresses the chirp into a single frequency bin by rescaling the time with a function that evolves faster than a typical chirp. In practice, each Hann-windowed segment is de-chirped before it is Fourier
transformed, by resampling it on the warped time
\begin{equation}
    \tau_\beta(t)=2\,\frac{e^{\beta(t+1)}-1}{e^{2\beta}-1}-1,
    \label{eq:warp}
\end{equation}
under which a chirp with the exponentially evolving frequency \(f(t)=f_c\,e^{\beta t}\)
becomes a tone of constant frequency. The segment is evaluated at the times \(t(\tau)\)
obtained by inverting Eq.~\eqref{eq:warp} on a uniform grid of \(k\) values of
\(\tau\in[-1,1]\), by linear interpolation and with the Jacobian of the warp. This is done for
ten equally spaced trial values \(\beta\in\{0,\,0.4/9,\,\dots,\,0.4\}\), where
\(\beta=\ln(f_{\rm end}/f_{\rm start})\) is the logarithmic frequency change across the token
span.

\textit{Peak finding and score.} For each trial value, the two channels are combined into
the joint amplitude spectrum
\begin{equation}
    S(\beta,f)=\big(|X_A(\beta,f)|^2+|X_E(\beta,f)|^2\big)^{1/2},
    \label{eq:joint_amplitude}
\end{equation}
where \(X_{A}\) and \(X_{E}\) are the Fourier transforms of the de-chirped windows of the
two channels. The maximum of \(S\) over \(\beta\) and over the frequencies between
\(10^{-3}\) and \(0.3\) cycles per sample (0.1--30~mHz) defines the token of the window. A
peak in bin \(\hat m\) of the warped transform corresponds to the chirp frequency
\(f_c=\hat m\,\hat\beta/(k\Delta t\,\sinh\hat\beta)\) at the window centre, where \(\hat\beta\) is
the trial value at the peak. The score of the token is the value of \(S\) at the peak,
without normalisation by a noise model. The amplitudes at \(t_{\rm start}\) and \(t_{\rm end}\) are read from transforms with the
weights \(\tfrac12(1\mp t)\) times the Hann window, which sum to the Hann window, and the
phases are the arguments of \(X_{A,E}\) at the peak, propagated to \(t=\mp\tfrac12\) along
the best-matching chirp.

\textit{Token features.} Each token is passed to the network as 161 features rather than its 13 raw numbers. Networks that take low-dimensional coordinates as input
have difficulty representing functions that vary rapidly with these
coordinates~\cite{Tancik:2020FourierFeatures}, and phases are periodic. Each time, frequency
and amplitude \(v\) of a token is therefore expanded in sine and cosine features at
octave-spaced frequencies,
\(\{\sin\omega_j v,\cos\omega_j v\}\) with \(\omega_j=2^j\,\pi/v_{\max}\), \(j=0,\dots,n-1\), where
\(n=10\) for times, \(8\) for frequencies and \(6\) for amplitudes, and \(v_{\max}\) is the
largest value of the field in the first eight batches processed by the network, after which
the frequencies are fixed. Phases are expanded in their first two harmonics,
\(\{\sin 2^j\varphi,\cos 2^j\varphi\}\), \(j=0,1\). For each span boundary, the phase difference
\(\varphi_E-\varphi_A\) (wrapped) and the clipped log ratio \(\ln(A_E/A_A)\in[-4,4]\) between
the \(E\) and \(A\) channels are expanded in three octave harmonics, and \(\ln(1+{\rm score})\)
is appended. This gives \(72+64+24+1=161\) features per token.

\textit{Transformer.} The 192 tokens are treated as an unordered set. Their features are
projected linearly to 128 dimensions and processed by four transformer encoder
layers~\cite{Vaswani:2017Attention} with four attention heads, a feed-forward width of 512,
GELU activations and a dropout rate of 0.1. No positional encoding is used, since every
token carries its own times and frequencies. The output is pooled by cross-attention with
eleven learned query vectors~\cite{Lee:2019SetTransformer} in one multi-head attention
layer, and each query output is mapped linearly to six numbers, which gives
\(\bm{h}_{\rm tok}\in\mathbb{R}^{66}\). Transformers have previously been used to summarise LISA data
for MBHB inference, with tokens formed from multibanded time- and frequency-domain samples
of the \(A\) and \(E\) channels~\cite{Srinivasan:2026bcz}, and to summarise wavelet
coefficients for flow-matching posterior estimation~\cite{Mao:2025xkg}. Our tokens are
instead measured from de-chirped windows, so that each token describes a local section of
the signal track.

\section{Singular value decomposition}\label{app:svd}

\noindent
The coefficients of Eq.~\eqref{eq:wiener} factorise into the Wiener gain
\(\lambda_i/(\lambda_i+\sigma^2)\) of the direction \(\bm{v}_i\) and the factor
\(1/\sqrt{\lambda_i}\), which expresses the coefficient in units of its signal standard
deviation. Fitting the basis on \(\bs\) rather than on \(\bx\) keeps its leading directions free of noise. The signals \(\bs\) are an
intermediate output of the simulator and are used only for this fit and for the noise estimate during training; the
observation enters \(\bm{h}_{\rm svd}\) only through the projections \(\bm{v}_i\cdot\bxobs\), in
the same way as the data of any simulation. A similar linear compression onto the leading
components of noiseless whitened waveforms is used for neural posterior estimation with
ground-based detectors, either as a fixed input representation~\cite{Green:2020dnx} or to
initialise the first layer of the embedding network~\cite{Dax:2021RNPE}.

\textit{Streaming update.} The basis is initialised from the first 512 noiseless signals of
the first training batches. Every further 512 signals \(\bs\), stacked as the rows of
\(\mathbf{S}\), update it by an SVD of
\begin{equation}
    \begin{bmatrix}\sqrt{1-a}\,\mathrm{diag}(\sqrt{\bm\lambda})\,\mathbf{V}\\
    \sqrt{a/512}\,\mathbf{S}\end{bmatrix},
\end{equation}
with \(a=0.02\), where the rows of \(\mathbf{V}\) are the current basis vectors; the 64
leading right-singular vectors and squared singular values replace \(\mathbf{V}\) and
\(\bm\lambda\). The basis is not centred, and it averages over roughly the last
\(512/a\approx2.6\times10^4\) signals. An orthogonal Procrustes rotation aligns each new basis
with the previous one, and the coefficients of Eq.~\eqref{eq:wiener} are expressed in the
rotated frame, so that their meaning changes little between updates. The noise variance
\(\sigma^2\) is a moving average, with the same rate \(a\) and updated at every training step, of the variance of \(\bx-\bs\) over each training batch. The basis and \(\sigma^2\) are updated only in the first ten epochs of each round, while the summary network is trained. The flows are conditioned on an exponential moving average (decay 0.995) of this streaming basis and of \(\sigma^2\), to which the streaming state is reset at the start of every round.

\section{Training details}\label{app:rounds}

\noindent
Table~\ref{tab:pipeline} lists the complete pipeline with the settings, the number of rounds and simulations and the run times of each stage. This appendix reports details that are not contained in Sec.~\ref{sec:tsfmpe} or in the table.

\begin{table*}[t]
    \caption{Overview of the inference pipeline applied to each observation, on a
    single H100 GPU. Stage~1 is the
    truncated sequential flow-matching posterior estimation of Sec.~\ref{sec:tsfmpe};
    stages~2 and~3 turn its result into an importance-weighted posterior with a
    controlled effective sample size (ESS). Numbers of rounds, simulations and run times are medians over all analyses
    of this paper; the total run time is 79~min per event.}
    \label{tab:pipeline}
    \begin{tabularx}{\textwidth}{@{}>{\raggedright\arraybackslash}p{0.15\textwidth}>{\raggedright\arraybackslash}X>{\raggedright\arraybackslash}X>{\raggedright\arraybackslash}p{0.16\textwidth}@{}}
        \toprule
        Stage & Operation & Settings & Output (cost) \\
        \midrule
        0. Forward model and data
        & Graph \(\btheta\to\bs\to\bx=\bs+\bn\to\) tokens: IMRPhenomD + LISA response for \(\bs\), Gaussian noise \(\bn\), whitened one-day \(A/E\) series \(\bx\) (Sec.~\ref{sec:simulation}); chirplet tokens of \(\bx\) (Sec.~\ref{sec:compression}). The observed data pass through the same processing.
        & Uniform prior of Table~\ref{tab:prior}; \(\phi_0,\psi\) simulated but marginalised; extrinsic parameters in the LISA frame.
        & \(\bx_{\rm obs}\in\mathbb{R}^{2\times8640}\); batched GPU simulations. \\
        1a. Initialisation
        & Draw from the prior and simulate the initial training set.
        & \(8\,000\) simulations; 20\% held out for validation.
        & Simulation buffer. \\
        1b. Flow training (each round)
        & Train the conditional flow \(q_c(\btheta\mid\bx)\) and the marginal flow \(q_m(\btheta)\) by flow matching on the buffer. Summary network \(\bm{h}(\bx)\): a transformer embedding of the chirplet tokens (66 dimensions) concatenated with the projections of \(\bx\) onto 64 SVD basis vectors, Wiener-weighted. The SVD basis is computed from the noiseless signals \(\bs\) of the training simulations (App.~\ref{app:svd}).
        & Velocity-field MLPs \(512\times6\); AdamW, learning rate \(3\times10^{-4}\), batch 128; exponential moving average (EMA) of the network weights with decay 0.995; summary network trained in the first 10 epochs of each round; early stopping on the validation negative log-likelihood (NLL).
        & \(q_c\), \(q_m\) and a 130-dimensional summary \(\bm{h}(\bx)\). \\
        1c. Truncation (region ladder)
        & Inner region \(I\): level set of \(q_c(\cdot\mid\bx_{\rm obs})\) at a \(4\sigma\) tail mass, intersected with the region it was constructed from; outer region \(O\supset I\) is the proposal. Expand when the mass of \(q_c(\cdot\mid\bx_{\rm obs})\) outside \(I\) exceeds the \(3\sigma\) tail mass; otherwise contract when a new region at \(4\sigma\) has at most 0.8 of the prior volume of \(I\), and hold if not. New parameters: prior truncated to \(O\), drawn by importance sampling from \(q_m\).
        & \(\min(4\,000,\,64\,000-n_{\rm act})\) new simulations per round, \(n_{\rm act}\) the number of active simulations; simulations outside \(O\) removed after accepted rounds.
        & Next-round buffer; repeat 1b--1c. \\
        1d. Stopping and read-out
        & Stop after 10 consecutive rejected rounds, after 5 consecutive rejected rounds on an unchanged, full buffer, after 200 rounds, or after 4\,h. Draw from \(q_c(\cdot\mid\bx_{\rm obs})\) within its \(3\sigma\) contour.
        & 5\,000 posterior draws.
        & SBI posterior (60 rounds, \(2.2\times10^{5}\) simulations; 60~min). \\
        2. Tail-robust fine-tuning
        & Draw the simulation parameters from a proposal \(g(\btheta)\) built from the SBI posterior \(q_c(\btheta\mid\bx_{\rm obs})\): its Gaussian base noise is widened by a factor of two, and its density is capped at a quantile by rejection, so that \(g\) covers the posterior and is nearly flat across it. Simulate and train a new conditional flow from scratch on these simulations. The new flow learns a posterior \(\propto\mathcal{L}\,g\), so its importance weights in stage~3 scale as \(p/g\) and vary little where \(g\) is flat.
        & Base noise \(\mathcal{N}(\mathbf{0},2^2\mathbf{I})\); draws accepted with probability \(\min(1,c/q_\tau)\), with \(q_\tau\) the density of the widened flow and \(c\) its 30\% quantile over the draws (computed along the flow ODE with a Hutchinson trace estimate); \(2\times10^{6}\) simulations; flow \(512\times6\) on the 64 SVD projections, \(8\times10^{5}\) steps or 45~min, whichever comes first, batch 1024, cosine learning-rate decay.
        & Fine-tuned flow \(q_r(\btheta\mid\bx_{\rm obs})\) (stages 2--3: 18~min). \\
        3. Neural importance sampling
        & Draw from \(q_r\) and weight by \(w\propto\mathcal{L}(\bx_{\rm obs}\mid\btheta)\,p(\btheta)/q_r(\btheta\mid\bx_{\rm obs})\), with the Whittle likelihood marginalised over \(\phi_0,\psi\) on a fine angular grid. Repeat with the SBI posterior \(q_c\) as the proposal and keep the proposal with the larger ESS.
        & 5\,000 draws, each obtained by integrating the flow ODE with 64 steps of the fourth-order Runge--Kutta (RK4) scheme; \(\log q\) is accumulated along the same trajectory; zero weight outside the prior.
        & Weighted posterior, ESS \\
        \bottomrule
    \end{tabularx}
\end{table*}

\subsection{Parameters and flow matching}\label{app:fmpe}

\noindent
We infer the nine source parameters other than \(\phi_0\) and \(\psi\), which are marginalised over (Sec.~\ref{sec:simulation}). The networks work in a latent space in which a parameter with the uniform prior \(\mathcal{U}(a_i,b_i)\) is mapped to \(\Phi^{-1}\big((\theta_i-a_i)/(b_i-a_i)\big)\), with \(\Phi\) the standard normal distribution function, so that the prior is \(\mathcal{N}(\mathbf{0},\mathbf{I}_9)\); we use \(\btheta\) also for these coordinates.

The conditional flow is a continuous normalising flow~\cite{Chen:2018NeuralODE} trained by flow matching~\cite{Lipman:2022FlowMatching,Liu:2022RectifiedFlow,Dax:2023ozk}, as also used for MBHBs in Refs.~\cite{Liang:2024new,Liang:2026FluxMC}. A velocity field \(\bv_c(\btheta_t,t,\bm{h})\), with the summary \(\bm{h}=\bm{h}(\bx)\) of Eq.~\eqref{eq:summary}, defines the ODE
\begin{equation}
    \frac{{\rm d}\btheta_t}{{\rm d}t}=\bv_c\big(\btheta_t,t,\bm{h}(\bx)\big),
    \qquad \btheta_0\sim\mathcal{N}(\mathbf{0},\mathbf{I}),
    \label{eq:flow_ode}
\end{equation}
whose solution at \(t=1\) is a draw from \(q_c(\btheta\mid\bx)\). With the straight path \(\btheta_t=(1-t)\,\btheta_0+t\,\btheta\) from a base draw to a simulated parameter, the loss is
\begin{equation}
    \begin{split}
    \mathcal{L}_c={}&\mathbb{E}_{t\sim p(t)}\,\mathbb{E}_{(\btheta,\bx)}\,
    \mathbb{E}_{\btheta_0\sim\mathcal{N}(\mathbf{0},\mathbf{I})}\\
    &\big\|\bv_c\big(\btheta_t,t,\bm{h}(\bx)\big)-(\btheta-\btheta_0)\big\|^2,
    \end{split}
    \label{eq:fm_loss}
\end{equation}
where the time is drawn from \(p(t)=(1-m)+m\,k\,t^{k-1}\) with \(k=8\) and \(m=0.5\), which favours values of $t$ close to 1, where the narrow posterior is resolved (cf.\ Ref.~\cite{Dax:2023ozk}). The density follows from the instantaneous change of variables~\cite{Chen:2018NeuralODE,Grathwohl:2019FFJORD},
\begin{equation}
    \ln q_c(\btheta\mid\bx)=\ln\mathcal{N}(\btheta_0;\mathbf{0},\mathbf{I})
    -\int_0^1\nabla_{\btheta_t}\!\cdot\bv_c\big(\btheta_t,t,\bm{h}(\bx)\big)\,{\rm d}t,
    \label{eq:cnf_density}
\end{equation}
with the ODE integrated backwards from \(\btheta_1=\btheta\); it is used for the validation loss and for the regions, while for importance sampling \(\ln q_c\) is accumulated along the forward sampling trajectory (App.~\ref{app:refine}). Eqs.~\eqref{eq:fm_loss} and \eqref{eq:cnf_density} are written in the whitened parameter frame described below; in terms of \(\btheta\), the base distribution is the Gaussian \(\mathcal{N}(\bmu,\bm\Sigma)\) of the training parameters and \(\ln q_c\) contains the additional term \(-\tfrac12\ln\det\bm\Sigma\). The marginal flow \(q_m(\btheta)\) has the same architecture with the conditioning set to zero and is trained with the same loss, \(\mathcal{L}_m\), on the same parameters; it models the distribution of the training parameters and is used to draw from the truncated prior. The summary network is trained jointly with \(\bv_c\) by minimising \(\mathcal{L}_c+\mathcal{L}_m\).

\textit{Networks and optimisation.} The velocity-field MLPs use SiLU activations; their input is the whitened parameter vector, 32 random Fourier features of the time~\cite{Tancik:2020FourierFeatures} and \(\bm{h}\) (zero for \(q_m\)). The whitening is a zero-phase component analysis (ZCA) transform, refitted to the training parameters at the start of every round (except for a flow that was rejected in the previous round), so that the velocity field sees a target of unit scale while the proposal contracts by many orders of magnitude. Each loss evaluation uses antithetic base draws \((\btheta_0,-\btheta_0)\). AdamW~\cite{Loshchilov:2019AdamW} with \(\beta_1=\beta_2=0.9\) and gradient clipping at norm 1 is applied separately to the conditional flow with the summary network and to the marginal flow; the learning rate is restored and training resumes from the EMA weights at the start of every round.

\subsection{Truncated proposals and regions}\label{app:truncation}

\noindent
The parameters of round \(r\) are drawn from the prior truncated to the region \(O_r\),
\begin{equation}
    \tilde p_r(\btheta)=\frac{p(\btheta)\,\mathbf{1}_{O_r}(\btheta)}
    {\int_{O_r}p(\btheta')\,{\rm d}\btheta'} .
    \label{eq:truncated_prior}
\end{equation}
The posterior that corresponds to this proposal equals \(p(\btheta\mid\bxobs)\) at \(\bxobs\) as long as \(O_r\) contains its support~\cite{Miller:2021hys,Deistler:2022_221004815}. The buffer combines simulations from several nested regions, but in practice all of them contain the inner region \(I\), so that the distribution of the training parameters is proportional to the prior on \(I\), which is all this argument requires.

The regions \(R_\alpha=\{\btheta:\ln q_c(\btheta\mid\bxobs)>c_\alpha\}\) are level sets that contain a fraction \(1-\alpha\) of the mass of \(q_c(\cdot\mid\bxobs)\), with \(\alpha(n\sigma)={\rm erfc}(n/\sqrt2)\), i.e.\ \(\alpha(3\sigma)=2.7\times10^{-3}\) and \(\alpha(4\sigma)=6.3\times10^{-5}\) independently of the dimension. The threshold \(c_\alpha\) is the \(\alpha\)-quantile of \(\ln q_c\) over \(65\,536\) draws each of \(q_c(\cdot\mid\bxobs)\) and \(q_m\), weighted by \(q_c/Q\) with \(Q=(q_c+q_m)/2\), with densities from a Hutchinson trace estimator with four Rademacher probes~\cite{Hutchinson:1989Trace,Grathwohl:2019FFJORD}. A region is frozen when it is constructed: it keeps copies of the two flows from which it was read off and is intersected with the region from which it was constructed; its threshold is lowered, if necessary, such that at least 1\% of the draws of the current marginal flow fall inside it. The candidate of a contraction in Sec.~\ref{sec:ladder} is \(C=R_{\alpha(4\sigma)}\cap I\), and an expansion also sets \(I\leftarrow O\). The mass \(m_{\rm out}\) is estimated from \(32\,768\) draws each of \(q_c(\cdot\mid\bxobs)\) and \(q_m\), with the same weights. The prior-volume ratio of \(C\) to \(I\) is the ratio of the summed weights \(p/q_m\) of one set of draws of the current marginal flow inside \(C\) and inside \(I\), so that the errors of numerator and denominator are correlated. Draws are added in batches of \(65\,536\), up to \(2^{20}\), until the ESS of this estimate reaches \(10^3\), which a contraction requires; after \(2^{18}\) draws, the search stops early if the ESS, extrapolated linearly to \(2^{20}\) draws, stays below half of the target.

\textit{Proposal.} The importance sampling of Sec.~\ref{sec:ladder} uses batches of \(65\,536\) draws of the marginal flow stored with \(O\), until the ESS of the pool reaches four times the number of parameters taken from it so far, including the request (at most 64 batches), and the parameters are resampled from it without replacement~\cite{Kool:2019GumbelTopK}, so that no parameter is simulated twice. After a contraction, half of every batch is drawn from the marginal flow stored with the new inner region, with weights computed from the prior and the mixture of the two flows.

\subsection{Rounds and buffer}\label{app:rounds_stop}

\noindent
Each simulation is assigned to the training or the validation set when it enters the buffer (one in five for validation). The validation NLL, \(-\ln q_c(\btheta\mid\bx)\) averaged over the validation set, is evaluated every three epochs with 32 Euler steps and the exact divergence; for early stopping, rows whose density integration diverges (more than 50 nats below the median of their batch) are excluded, while the best-epoch restore and the round acceptance use the mean over all rows. A round ends when the validation NLL has not improved for 12 epochs, or after 200 epochs, and each network is restored to its best epoch. The round is accepted if the conditional flow improves on its best previous version on the same validation set; otherwise, that version is kept and the round counts as rejected (the marginal flow is compared separately). Training stops after 10 consecutive rejected rounds, after 5 consecutive rejected rounds on an unchanged, full buffer, after 200 rounds, or after a wall-clock limit of 4~h for a single source. Draws from a flow use 128 Euler steps. After an accepted round, the simulations outside the new \(O\) are marked as removed and deleted oldest first, as long as at least \(8\,000\) simulations remain. Since the number of new simulations per round is capped as in Table~\ref{tab:pipeline}, the buffer never holds more than \(64\,000\) active simulations and simulation is paused while a round trains.

\subsection{Final step}\label{app:refine}

\noindent
\textit{Fine-tuning.} The fine-tuned flow \(q_r\) has the same velocity-field architecture and time distribution as \(q_c\), but it is conditioned only on the projections \(\bm{h}_{\rm svd}\), whose 64 basis vectors are computed once from \(16\,384\) noiseless signals of the stage-2 simulations with the weighting of Eq.~\eqref{eq:wiener}, using a per-component noise variance estimated from the projected residuals of the first simulations. In addition to the settings in Table~\ref{tab:pipeline}, the exponential moving average uses a decay of 0.999, and \(4\times10^{4}\) of the \(2\times10^{6}\) simulations are held out for validation. The noise of the Hutchinson estimate of the density of \(g\) affects only where the simulations are placed, not the target of the importance sampling.

\textit{Importance sampling.} Each proposal flow provides \(N=5\,000\) draws (64 RK4 steps, exact divergence), which are converted to the solar-system-barycentre frame; draws outside the prior ranges in that frame receive zero weight. For the dominant harmonic of IMRPhenomD, the whitened signal is a linear combination of four basis waveforms, computed at \(\phi_0,\psi\in\{0,\pi/4\}\), with coefficients that are products of \((\cos2\phi_0,\sin2\phi_0)\) and \((\cos2\psi,\sin2\psi)\). The Whittle log-likelihood of the whitened data in the analysis band,
\begin{equation}
    \ln\mathcal{L}(\bx\mid\btheta,\phi_0,\psi)=-\frac{M}{N_t}\,\big\|\bx-\bs(\btheta,\phi_0,\psi)\big\|^2
    +{\rm const},
\end{equation}
with \(N_t=8640\) samples per channel and \(M\) frequency bins in the band (by Parseval's theorem), is therefore a quadratic form in these coefficients. It is evaluated on a uniform grid of \(5\,760\times5\,760\) points in \((\phi_0,\psi)\in[0,\pi)^2\), and \(\mathcal{L}(\bx\mid\btheta)\) is the average over the grid, computed as a log-sum-exp; a coarser grid underestimates \(\ln\mathcal{L}\) at the highest SNRs.

\section{Nested-sampling analyses}
\label{app:ns}

\noindent
The NS posteriors are computed with \texttt{mbhb-ns} (\url{https://github.com/lisa-falcon/mbhb-ns}), with the same data, prior (Table~\ref{tab:prior}) and forward model as the SBI analyses: the IMRPhenomD waveform~\cite{Husa:2015IMRPhenomD,Khan:2015IMRPhenomD} of \texttt{ripple}~\cite{Edwards:2023ripple}, the response of \texttt{gw\_response}~\cite{GWresponse} and the same processing of the signals, all written in JAX~\cite{JAX:2018}. The likelihood is marginalised over \(\phi_0\). The base sampling algorithm is nested sampling~\cite{Skilling:2006gxv} with differential-evolution moves, following \texttt{NestDE}~\cite{Alvey:2026wpg}, with a batch of live points replaced in parallel on the GPU in each iteration, as in GPU-accelerated nested slice sampling~\cite{Yallup:2026wnr}. For overlapping signals, the sources are labelled by the order of their coalescence times, as in the SBI analysis, here in the solar-system-barycentre (SSB) frame (Sec.~\ref{sec:overlap}), and each move updates one source, similar to the slice-within-Gibbs kernel of Ref.~\cite{Yallup:2026swig}. Inside the sampler, the likelihood is approximated by relative binning~\cite{Zackay:2018qdy} around a fiducial source found from the data, and the posterior samples are then reweighted with the exact likelihood so that the posterior and the evidence are those of the exact likelihood, up to the Monte Carlo error of the reweighting. On a single NVIDIA RTX 4500 Ada GPU, one NS run takes approximately 33~min for the Radler data, and approximately 6~min and 16~min for the two- and three-source data sets, respectively. For the injections, the median run time is 41~s, with about 90\% of runs finishing within 25~min and the longest taking 2.1~h.

\textit{Sampling coordinates.} Each source is sampled in coordinates in which the posterior is close to a Gaussian; they are a bijection of the parameters, up to one auxiliary variable with a standard normal prior and a restriction of \(\rho\) (below) to \(\pm1.5\) around its fiducial value with a corresponding correction of the evidence, with the prior transformed by the Jacobian. They are the sky position \((\lambda_L,\beta_L)\) in the LISA frame; the arrival time at LISA, minus a shift that depends on the masses and spins, instead of \(t_c\); \(\rho=\log_{10}R-\log_{10}D_L\), with \(R\) the response of LISA to a source at unit distance, i.e.\ the logarithm of the SNR up to a constant; and a Gaussian vector whose direction gives the polarisation state \((\cos\iota,4\psi_L)\) on a sphere, rotated such that the most likely state is at a fixed point. The intrinsic parameters are unchanged. The reflection of the sky position through the plane of the LISA constellation and the rotations of \(\lambda_L\) by a quarter and a half turn are used as additional moves between the sky modes.

\section{SNR and ESS values of injection study}
\label{app:injections}

\noindent
Table~\ref{tab:injections} lists the SNR and the final ESS of every injection.

\begin{table*}[!t]
    \caption{Optimal \(A/E\) signal-to-noise ratio and ESS of the final NIS posterior (in \% of the
    5\,000 importance-weighted draws) for each of the 100 injections. Median SNR 218; median ESS 16.71\%, minimum 1.42\%. The posterior comparisons and posterior samples of all injections are available at \url{https://huggingface.co/datasets/lisa-falcon/mbhb-posteriors}.}
    \label{tab:injections}
    \begin{tabular*}{\textwidth}{@{\extracolsep{\fill}}rrr|rrr|rrr|rrr@{}}
        \toprule
        Index & SNR & ESS [\%] & Index & SNR & ESS [\%] & Index & SNR & ESS [\%] & Index & SNR & ESS [\%] \\
        \midrule
        000 & 446 & 48.20 & 025 & 1004 & 71.71 & 050 & 352 & 24.78 & 075 & 219 & 61.84 \\
        001 & 3657 & 7.55 & 026 & 1553 & 6.66 & 051 & 756 & 46.65 & 076 & 89 & 14.02 \\
        002 & 72 & 23.29 & 027 & 42 & 7.32 & 052 & 869 & 42.19 & 077 & 83 & 15.29 \\
        003 & 29 & 13.46 & 028 & 129 & 9.71 & 053 & 118 & 27.13 & 078 & 1420 & 20.43 \\
        004 & 754 & 45.19 & 029 & 20 & 5.49 & 054 & 305 & 70.92 & 079 & 104 & 35.57 \\
        005 & 186 & 31.38 & 030 & 826 & 60.50 & 055 & 132 & 8.50 & 080 & 1683 & 42.30 \\
        006 & 610 & 13.20 & 031 & 270 & 15.44 & 056 & 1366 & 16.36 & 081 & 101 & 14.35 \\
        007 & 668 & 39.59 & 032 & 132 & 13.56 & 057 & 91 & 12.12 & 082 & 57 & 18.38 \\
        008 & 33 & 9.65 & 033 & 114 & 14.95 & 058 & 431 & 10.24 & 083 & 35 & 6.72 \\
        009 & 33 & 8.61 & 034 & 305 & 35.07 & 059 & 86 & 11.55 & 084 & 203 & 69.83 \\
        010 & 52 & 11.16 & 035 & 126 & 24.04 & 060 & 1078 & 51.08 & 085 & 106 & 41.54 \\
        011 & 0.8 & 11.46 & 036 & 505 & 32.00 & 061 & 231 & 25.21 & 086 & 944 & 1.42 \\
        012 & 341 & 7.34 & 037 & 412 & 14.88 & 062 & 1322 & 4.16 & 087 & 23 & 10.41 \\
        013 & 242 & 14.54 & 038 & 1128 & 29.52 & 063 & 92 & 25.32 & 088 & 189 & 9.13 \\
        014 & 241 & 21.29 & 039 & 273 & 9.04 & 064 & 20 & 18.47 & 089 & 826 & 6.42 \\
        015 & 64 & 18.79 & 040 & 225 & 48.89 & 065 & 52 & 14.79 & 090 & 4017 & 6.02 \\
        016 & 517 & 26.86 & 041 & 39 & 7.72 & 066 & 44 & 4.12 & 091 & 634 & 14.64 \\
        017 & 204 & 7.37 & 042 & 2571 & 73.18 & 067 & 188 & 44.33 & 092 & 1257 & 91.61 \\
        018 & 62 & 24.24 & 043 & 2506 & 15.83 & 068 & 309 & 23.06 & 093 & 95 & 6.34 \\
        019 & 117 & 4.26 & 044 & 665 & 67.61 & 069 & 668 & 11.73 & 094 & 211 & 22.51 \\
        020 & 121 & 25.15 & 045 & 711 & 15.01 & 070 & 379 & 17.05 & 095 & 166 & 17.47 \\
        021 & 28 & 10.52 & 046 & 804 & 9.36 & 071 & 76 & 10.96 & 096 & 918 & 51.92 \\
        022 & 51 & 14.06 & 047 & 155 & 29.97 & 072 & 95 & 26.40 & 097 & 321 & 51.45 \\
        023 & 595 & 54.03 & 048 & 1237 & 11.31 & 073 & 75 & 23.44 & 098 & 79 & 13.38 \\
        024 & 216 & 32.96 & 049 & 8.4 & 5.81 & 074 & 1576 & 20.81 & 099 & 330 & 28.86 \\
        \bottomrule
    \end{tabular*}
\end{table*}

\section{Details of the multi-source analyses}
\label{app:multi_source}

\noindent
Each estimator node infers the nine parameters of its source from an 11-dimensional latent vector, in which \(\phi_0\) and \(\psi\) are marginalised, so that the \(N\) nodes together infer \(9N\) dimensions. The nodes share one training buffer of at most 128\,000 simulations, on which every node trains in each round and updates its own proposal region. A node stops after 200 rounds or when its validation loss has not improved for 10 rounds, or for 5 rounds once the buffer is full and no longer changes. For two sources the nodes ran for 152 and 166 rounds (\(6.8\times10^5\) simulations, 7.0~h on one H100 GPU), for three sources 198, 200 and 163 rounds (\(1.3\times10^6\) simulations, 13.8~h). The three-source run was restarted once from its per-round checkpoints, after its third node had stopped at round 42 while the other two were still training; the numbers include both parts.

\textit{Gibbs (i-SIR) sampler.} For each source \(l\), a conditional flow \(q_l(\btheta_l\mid\bm r_l)\), with the same architecture and SVD conditioning as \(q_r\), is trained on \(10^6\) single-source simulations. It is conditioned on the residual \(\bm r_l=\bxobs-\sum_{j\neq l}\bs_j\), the data minus the signals \(\bs_j\) of the other sources at their current parameters, and its training parameters are drawn from the widened SBI posterior \(g\) of the fine-tuning (Fig.~\ref{fig:schematic_2}). 512 chains are started from draws of the SBI posterior \(q_c\). In each sweep the sources are updated in turn: \(K-1=7\) candidates are drawn from \(q_l(\cdot\mid\bm r_l)\), and the new state is selected among them and the current state with probabilities proportional to \(\mathcal{L}(\bm r_l\mid\btheta_l)\,p(\btheta_l)/q_l(\btheta_l\mid\bm r_l)\), which vanish if the ordering of the coalescence times is violated; \(\phi_{0,l}\) and \(\psi_l\) are then drawn from their conditional posterior on a grid. Each update leaves the conditional posterior of source \(l\) invariant for any proposal~\cite{Andrieu:2010PMCMC,Andrieu:2018iSIR}, so the chains target the exact joint posterior and the flows only set the efficiency. In practice, candidates whose \(\ln\mathcal{L}\) lies more than 1000 below the best of their set receive zero weight, the current state is excluded from the candidates in the first 20 sweeps, and chains that are trapped at the end of the burn-in are restarted from healthy ones; these safeguards only act on chains far from the posterior, and no chain was dropped in either analysis. We run 300 sweeps and discard the first 60, which gives \(N_{\rm s}=512\times240=122\,880\) samples. On one H100 GPU, training the flows \(q_l\) takes approximately 16~min (23~min) and running the chains takes approximately 1.7~h (2.5~h) for two (three) sources, so that the Gibbs (i-SIR) stage takes 2.0~h (2.9~h) in total. The MCMC ESS of each parameter is the smaller of its bulk ESS, computed from the rank-normalised samples, and its tail ESS, computed from the indicators of the 5\% and 95\% quantiles~\cite{Vehtari:2021Rhat}. Both are estimated from the chains split into halves, including the variance between the chains, with Geyer's initial monotone sequence~\cite{Geyer:1992PracticalMCMC}. For each source we quote the smallest MCMC ESS over its nine parameters: 17.7\% and 44.9\% for two sources, 43.3\%, 31.2\% and 21.1\% for three sources. Convergence is checked with the rank-normalised split-\(\hat R\) statistic~\cite{Gelman:1992Rhat,Vehtari:2021Rhat}, whose largest value is 1.010 for two and 1.008 for three sources.

\begin{figure*}[t]
\begin{center}
    \includegraphics[width=\textwidth]{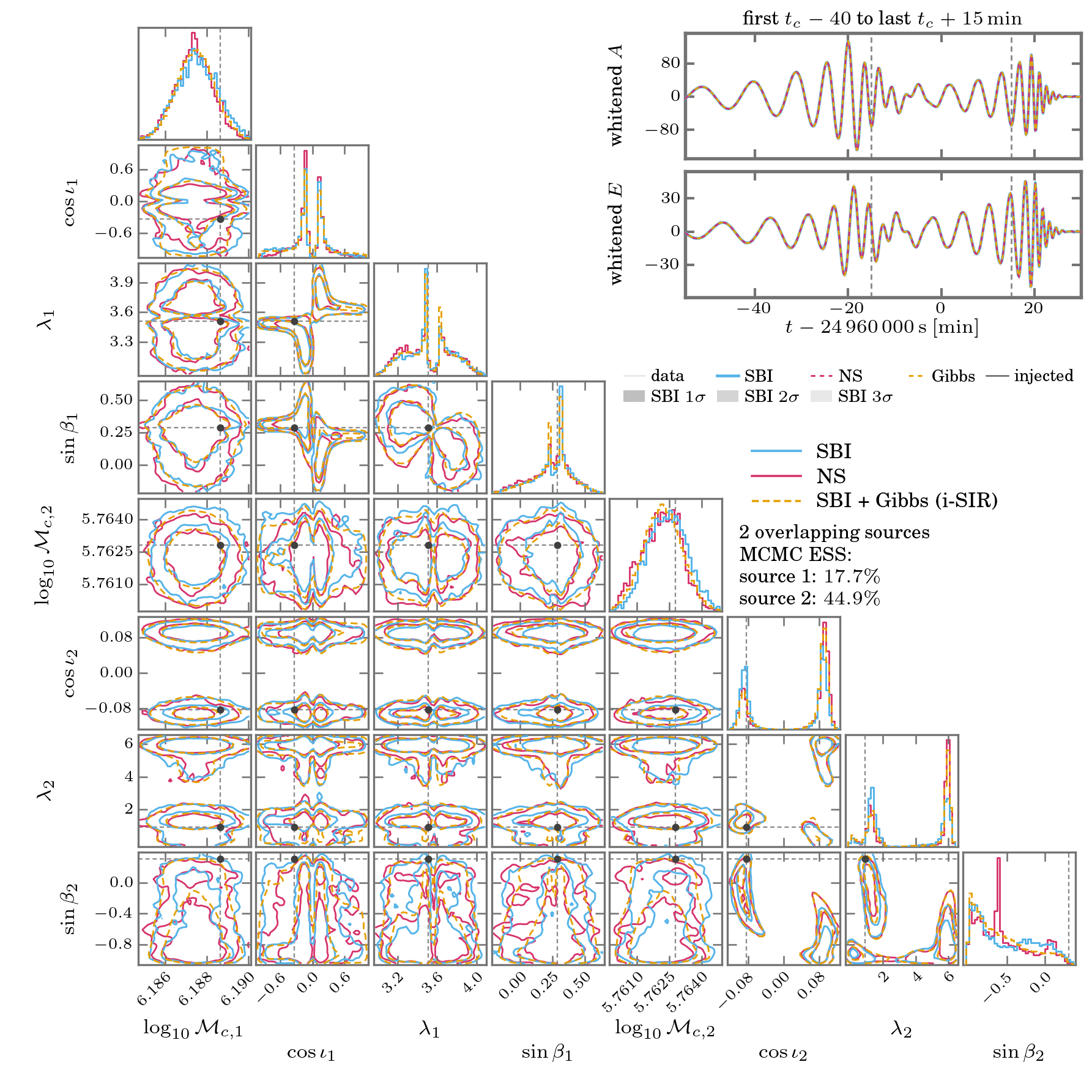}
 \captionof{figure}[Two overlapping MBHB signals: four parameters per source]{Posteriors of \(\log_{10}\mathcal{M}_c\), \(\cos\iota\), \(\lambda\) and \(\sin\beta\) of both sources for two overlapping MBHB signals (Fig.~\ref{fig:3sources}a): 68.3\% and 95.4\% credible contours of the SBI (sky blue, solid), NS (magenta, solid) and SBI\,+\,Gibbs (i-SIR) (orange, dashed) posteriors, with the MCMC ESS defined in App.~\ref{app:multi_source}. Subscripts label the sources in order of coalescence time; grey lines mark the true parameters. Upper right: waveform reconstruction as in Fig.~\ref{fig:3sources}.}
    \label{fig:overlap_2src_corner}
\end{center}
\end{figure*}

\begin{figure*}[t]
\begin{center}
    \includegraphics[width=\textwidth]{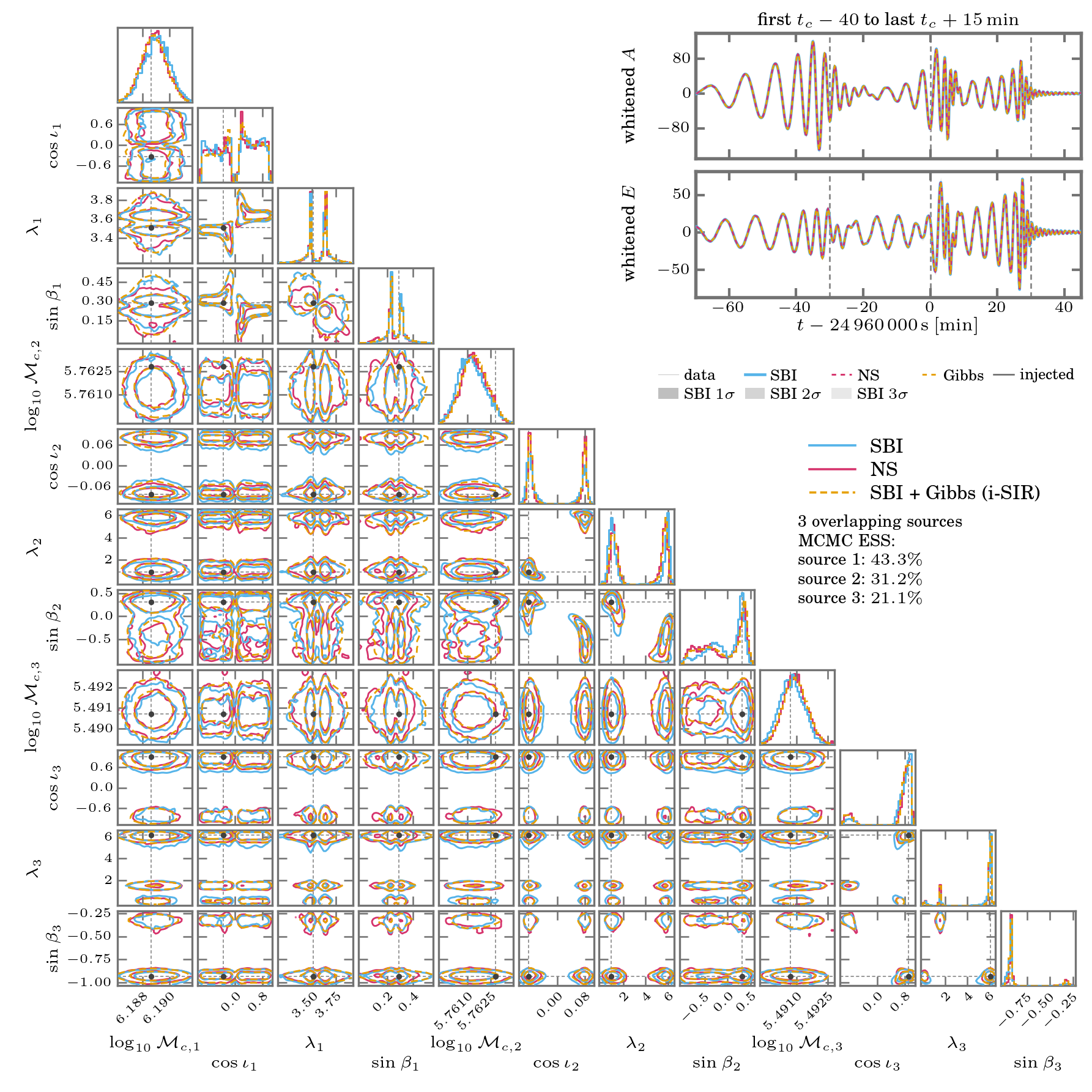}
    \captionof{figure}[Three overlapping MBHB signals: four parameters per source]{Same as Fig.~\ref{fig:overlap_2src_corner}, for three overlapping MBHB signals (see Fig.~\ref{fig:3sources}b).}
    \label{fig:overlap_3src_corner}
\end{center}
\end{figure*}

\textit{Posteriors.} Figures~\ref{fig:overlap_2src_corner} and \ref{fig:overlap_3src_corner} show four parameters per source for the two- and three-source examples shown in Fig.~\ref{fig:3sources}. This reduction in the parameter space is for presentation purposes only, the complete set of posteriors is available at \url{https://huggingface.co/datasets/lisa-falcon/mbhb-posteriors}.

\end{document}